\pdfoutput=1
\documentclass[11pt]{scrartcl}

\usepackage[left=2cm,right=2cm, top=2cm]{geometry}
\usepackage{microtype}
\usepackage{multicol}

\usepackage{amsmath}
\usepackage{amsthm}
\usepackage{amsfonts}
\usepackage{nicefrac}

\usepackage{libertine}
\usepackage[T1]{fontenc}
\usepackage[libertine]{newtxmath}

\usepackage{hyperref}
\hypersetup{
    pdfencoding=auto, 
    psdextra,
    colorlinks=true,
    citecolor=green!40!black,
    linkcolor=red!50!black,
    urlcolor=blue!80!black
}
\usepackage{cleveref}
\usepackage{doi}
\usepackage{natbib}

\usepackage{graphicx}
\usepackage{xcolor}
\usepackage{tikz}
\usetikzlibrary{arrows.meta}
\usepackage{colortbl}
\definecolor{winnergold}{HTML}{F2C445}
\definecolor{examplegreen}{RGB}{0,85,55}
\usepackage[most]{tcolorbox}
\usepackage{wrapfig}

\usepackage{enumitem}
\setlist[itemize]{noitemsep, topsep=0pt}
\usepackage{booktabs}

\usepackage{algorithm}
\usepackage{algorithmic}

\usepackage{xspace}
\usepackage{comment}

\newcommand{\probName}[1]{\textsc{#1}\xspace}
\newcommand{\Winner}[1][\R]{\probName{#1-Winner}}
\newcommand{\Verify}[1][\R]{\probName{#1-Verify}}

\newcommand{\V}{V}
\newcommand{\C}{C}
\newcommand{\R}{\ensuremath{\mathcal{R}}}

\newcommand{\ord}{\succ}
\newcommand{\score}{\operatorname{score}}

\newcommand{\Oh}[1]{{\mathcal{O}\left(#1\right)}}

\NewDocumentCommand{\cc}{ O{} O{} m }{\mbox{%
    \expandafter\ifx\expandafter\relax\detokenize{#2}\relax\else{#2-}\fi%
    \textsf{#3}%
    \expandafter\ifx\expandafter\relax\detokenize{#1}\relax\else{-#1}\fi%
    }\xspace}
\newcommand{\DeclareComplexityLowerBound}[1]{%
  \expandafter\newcommand\csname #1\endcsname{\cc{#1}}%
  \expandafter\newcommand\csname #1h\endcsname{\cc[hard]{#1}}%
  \expandafter\newcommand\csname #1hness\endcsname{\cc[hardness]{#1}}%
  \expandafter\newcommand\csname #1c\endcsname{\cc[complete]{#1}}%
  \expandafter\newcommand\csname #1cness\endcsname{\cc[completeness]{#1}}%
}
\newcommand{\DeclareComplexityLowerBoundParam}[2]{%
  \expandafter\newcommand\csname #1\endcsname[1][#2]{\cc{#1[##1]}}%
  \expandafter\newcommand\csname #1h\endcsname[1][#2]{\cc[hard]{#1[##1]}}%
  \expandafter\newcommand\csname #1hness\endcsname[1][#2]{\cc[hardness]{#1[##1]}}%
  \expandafter\newcommand\csname #1c\endcsname[1][#2]{\cc[complete]{#1[##1]}}%
  \expandafter\newcommand\csname #1cness\endcsname[1][#2]{\cc[completeness]{#1[##1]}}%
}
\newcommand{\DeclareComplexityUpperBound}[1]{
  \expandafter\newcommand\csname #1\endcsname{\cc{#1}}%
}

\DeclareComplexityLowerBound{NP}
\DeclareComplexityLowerBound{coNP}
\DeclareComplexityLowerBound{paraNP}
\DeclareComplexityLowerBoundParam{W}{1}
\DeclareComplexityLowerBoundParam{coW}{1}
\DeclareComplexityUpperBound{FPT}
\DeclareComplexityUpperBound{XP}
\DeclareComplexityLowerBound{FNP}
\newcommand{\poly}{\cc{P}}

\newtheorem{theorem}{Theorem}

\newtheorem{claim}{Claim}
\Crefname{claim}{Claim}{Claims}
\newtheorem{lemma}{Lemma}
\newtheorem{corollary}{Corollary}
\newcommand{\proofsubparagraph}[1]{\smallskip\emph{#1}\hspace{0.15cm}}
\newenvironment{claimproof}{\begin{proof}}{\end{proof}}
\newtheorem{definition}{Definition}

\theoremstyle{definition}
\newenvironment{example}{\begin{tcolorbox}[enhanced,breakable,colback=blue!3,colframe=blue!3,sharp corners,left=4pt,right=4pt,bottom=4pt,top=4pt]\begin{myExample}}{\end{myExample}\end{tcolorbox}}
\newtheorem{myExample}{Example}
\Crefname{myExample}{Example}{Examples}
\newtheorem{remark}{Remark}

\title{{\Large Consistent and Proportional Approval-Based Multiwinner Rules}}

\usepackage{authblk}

\author[1]{Georgios Papasotiropoulos}
\author[2,3]{Šimon Schierreich}

\affil[1]{University of Warsaw, Warsaw, Poland}
\affil[2]{AGH University of Krakow, Kraków, Poland}
\affil[3]{Czech Technical University in Prague, Prague, Czechia}

\date{\vspace{-1cm}}

\begin{document}

\maketitle

\begin{center}
    \textbf{Abstract}
\end{center}
\begin{abstract}
    \noindent We study the extent to which polynomial-time computable rules for approval-based committee elections can satisfy both consistency and proportionality.
    We identify neutrality as a key obstacle to achieving these desiderata simultaneously.
    Even for a weak form of neutrality and a very basic form of proportionality, every consistent rule satisfying both is intractable: finding a winning committee is $\FNP$-hard and thus cannot be done in polynomial time unless $\cc{P}=\NP$, while verifying whether a given committee wins is not even in~$\NP$ unless~$\NP=\coNP$.
    Once neutrality is dropped, positive results become possible.
    We introduce two consistent, polynomial-time computable rules, one extending the D'Hondt method and one satisfying justified representation.
    For other notions of proportionality, however, relaxing neutrality does not suffice, as neither perfect representation nor laminar proportionality is compatible with consistency, regardless of computational assumptions.
\end{abstract}

\section{Introduction}
\label{sec:intro}

In an approval-based committee (ABC) election~\citep{fal-sko-sli-tal:ch:multiwinner-voting,lac-sko:b:multiwinner-voting-with-approval-preferences}, each voter approves a subset of the candidates, and a voting rule selects winning committees of a given size. 
A central question in the design of voting rules is which
desirable properties can be achieved together, and at what
computational cost. We study the three fundamental
properties that we present below, namely, consistency, proportionality, and neutrality.
We first establish computational barriers to combining these
requirements for some notions of proportionality, and
unconditional incompatibilities with consistency for others.
Positive results are already known when consistency, proportionality, or computational tractability is relaxed.
We instead relax neutrality and obtain efficient rules for certain
proportionality guarantees.

\begin{description}
    \item[Consistency.] Consider two disjoint groups of voters who hold separate elections over the same candidates and with the same committee size. If some committees win in both elections, \emph{consistency}~\citep{you:j:social-choice-scoring-functions}, also known as \emph{reinforcement}~\citep{mou:b:axioms-of-cooperative-decision-making,mye:j:axiomatic-derivation-of-scoring-rules-without-the-ordering-assumption}, requires that exactly these committees win when the two groups are brought together. It is one of the classical axioms of social choice theory~\citep{smi:j:aggregation-of-preferences-with-variable-electorate,you:j:an-axiomatization-of-bordas-rule} and central to characterizations of voting rules, including committee scoring rules~\citep{sko-fal-sli:j:axiomatic-characterization-of-committee-scoring-rules,lac-sko:j:consistent-approval-based-multi-winner-rules,don-led:c:refined-characterizations-of-approval-based-committee-scoring-rules}.\looseness-1
    
    \item[Proportionality.] A fundamental consideration in committee elections is proportional representation~\citep{elk-fal-sko-sli:j:properties-of-multiwinner-voting-rules,azi-bri-con-elk-fre-wal:j:justified-representation-in-approval-based-committee-voting,san-elk-lac-fer-fis-bas-sko:j:proportional-justified-representation}: groups of voters who share common preferences should receive representation in the committee that is proportional to their size. The literature offers a rich collection of axioms formalizing this intuition~\citep{bri-las-sko:j:multiwinner-approval-rules-as-apportionment-methods,pet-sko:c:proportionality-and-the-limits-of-welfarism,bri-pet:c:robust-and-verifiable-proportionality-axioms}. Two of them are central to our work: \emph{D'Hondt extension}, which requires that the rule allocates seats as the D'Hondt method does whenever voters vote for disjoint parties, and \emph{justified representation} (JR), which requires that no sufficiently large group of voters with a commonly approved candidate is left without a representative. We also study the axioms of perfect representation~\citep{san-elk-lac-fer-fis-bas-sko:j:proportional-justified-representation} and laminar proportionality \citep{pet-sko:c:proportionality-and-the-limits-of-welfarism}.
    
    \item[Neutrality.] This axiom requires that candidates be treated symmetrically: renaming the candidates should simply rename the winning committees accordingly. It is a standard principle in social choice theory~\citep{may:j:a-set-of-independent-necessary-and-sufficient-conditions-for-simple-majority-decision,lac-sko:b:multiwinner-voting-with-approval-preferences}, natural whenever nothing distinguishes the candidates beyond the voters' preferences. In some applications, however, candidates do differ, for example in externally assessed quality~\citep{son-yen:j:affirmative-action-in-india-via-vertical-horizontal-and-overlapping-reservations,boe-don-kre-utk:t:approval-based-multiwinner-voting-with-candidate-qualities}, in priority, in demographic attributes relevant for diversity~\citep{bra:j:constrained-approval-voting,lan-sko:j:multi-attribute-proportional-representation,bre-fal-iga-lac-sko:c:multiwinner-elections-with-diversity-constraints,cel-hua-vis:c:multiwinner-voting-with-fairness-constraints,boh-bre-flu:c:maximizing-index-diversity-in-committee-elections}, or when a fixed order of candidates is used, e.g.,
for tie-breaking~\citep{mou:b:axioms-of-cooperative-decision-making,obr-elk-haz:c:ties-matter-complexity-of-voting-manipulation-revisited},
or to reflect the order of candidate arrival in online elections~\citep{do-her-lan-sko:c:online-approval-committee-elections}.
\end{description}

No known rule is consistent, proportional, neutral, and polynomial-time computable. Each of the following prominent rules misses exactly one of these properties. \emph{Approval Voting} (AV)~\citep{bra-fis:b:approval-voting} is neutral, consistent, and polynomial-time computable, but fails even basic notions of proportionality~\citep{azi-bri-con-elk-fre-wal:j:justified-representation-in-approval-based-committee-voting}. The \emph{Method of Equal Shares} (MES)~\citep{pet-sko:c:proportionality-and-the-limits-of-welfarism,pet-pie-sko:c:proportional-participatory-budgeting-with-additive-utilities} is neutral, proportional, and polynomial-time computable, but fails consistency~\citep{lac-sko:b:multiwinner-voting-with-approval-preferences}. \emph{Proportional Approval Voting} (PAV)~\citep{thi:j:om-flerfoldsvalg} is neutral, proportional, and consistent~\citep{lac-sko:j:consistent-approval-based-multi-winner-rules}, but is \NPh to compute~\citep{azi-gas-gud-mac-mat-wal:c:computational-aspects-of-multi-winner-approval-voting,sko-fal-lan:j:finding-a-collective-set-of-items}.

\subsection*{Our Contributions}

We first focus on \emph{neutral rules} and establish
computational barriers to combining consistency and
proportionality. In fact, the barriers apply even if we replace both proportionality and neutrality by much weaker requirements: \emph{one-to-one representation}, which only requires that every voter approves a committee member in elections with as many voters as seats and pairwise disjoint, sufficiently large ballots, and \emph{equal treatment of identical candidates}, which requires that candidates approved by exactly the same voters are interchangeable in winning committees. In particular, for every rule satisfying consistency and these two axioms, finding a winning committee is $\FNP$-hard, and deciding whether a given committee wins is not in $\NP$ unless $\NP=\coNP$. The hardness holds even if every candidate is approved by exactly three voters, and this is tight, since PAV satisfies consistency, neutrality, and strong notions of proportionality, while being polynomial-time computable when every candidate is approved by at most two voters~\citep{las-sor:c:algorithms-for-structured-elections-under-thiele-voting-rules}.

\citet[Question Q5]{lac-sko:b:multiwinner-voting-with-approval-preferences} ask whether there exists a polynomial-time computable rule that is consistent and proportional 
(specifically, in the sense of D'Hondt extension). Such a rule must violate neutrality, anonymity, or continuity~\citep{lac-sko:j:consistent-approval-based-multi-winner-rules}, where the latter two axioms are defined in \Cref{sec:axioms}.
Our results sharpen this observation:
unless $\cc{P}=\NP$, a polynomial-time rule that answers their question has to give up neutrality, whatever it does regarding anonymity and continuity. Relaxing neutrality is more than a way around the hardness: in practice, candidates are not always interchangeable, as we discuss above.\looseness-1

We therefore turn to \emph{non-neutral rules} and show that giving up neutrality is not only necessary, unless~$\cc{P}=\NP$, but also sufficient to answer the question by \citet[Question Q5]{lac-sko:b:multiwinner-voting-with-approval-preferences}. We propose two rules, HAVOC and SIFT; both are consistent and polynomial-time computable, and both rely on a fixed order of the candidates, which is what breaks neutrality.

In HAVOC, every voter gives $1$ point to the first approved candidate in this order, $\nicefrac{1}{2}$ to the second, $\nicefrac{1}{3}$ to the third, and so on, and the $k$ candidates with the most points win. HAVOC extends the D'Hondt method in the sense of \citet{bri-las-sko:j:multiwinner-approval-rules-as-apportionment-methods} and thereby answers the question of \citet{lac-sko:b:multiwinner-voting-with-approval-preferences} affirmatively, violating only neutrality among the three axioms they name. For the stronger form of D'Hondt extension used by \citet{lac-sko:j:consistent-approval-based-multi-winner-rules}, in contrast, our hardness results apply even to non-neutral rules (\Cref{cor:strong-dhondt}).

The harmonic point values used by HAVOC are forced, since no other values (up to scaling) extend D'Hondt. However, no rule of this form satisfies JR, whatever its point values. We therefore also introduce SIFT, which is inspired by the greedy procedures of \citet{azi-bri-con-elk-fre-wal:j:justified-representation-in-approval-based-committee-voting} and \citet{do-her-lan-sko:c:online-approval-committee-elections}. It processes the candidates in the fixed order and selects a candidate whenever at least~$\nicefrac{n}{k}$ of its supporters remain unrepresented. SIFT satisfies JR but does not extend D'Hondt, and whether a single consistent, polynomial-time computable rule can achieve both, let alone stronger guarantees, remains open. We also analyze further axiomatic properties of both rules (\Cref{sec:axioms}).

Finally, we consider two further proportionality requirements from the literature, \emph{perfect representation}~\citep{san-elk-lac-fer-fis-bas-sko:j:proportional-justified-representation} and \emph{laminar proportionality}~\citep{pet-sko:c:proportionality-and-the-limits-of-welfarism,los-chr-gro:c:proportional-budget-allocations}. Each is already known to be out of reach for a class of rules: unless~$\poly=\NP$, no polynomial-time computable rule satisfies perfect representation~\citep{san-elk-lac-fer-fis-bas-sko:j:proportional-justified-representation}, and no welfarist rule satisfies laminar proportionality~\citep{pet-sko:c:proportionality-and-the-limits-of-welfarism}. We show that both are incompatible with consistency altogether (\Cref{thm:pr-lp-impossible}): no consistent rule satisfies either of them, whether or not it is welfarist, neutral, or polynomial-time computable.

\begin{figure}[t]
    \centering
    \definecolor{propgreen}{RGB}{0,85,55}
    \definecolor{propred}{RGB}{135,35,40}

    \begin{tikzpicture}[
    scale=1.3, transform shape,
    font=\scriptsize,
    every node/.style={align=center, inner sep=2pt},
    axiom/.style={minimum width=1.95cm, minimum height=.70cm},
        positive/.style={axiom, draw=propgreen, line width=.8pt},
        negative/.style={axiom, draw=propred, line width=.8pt, dashed},
        implies/.style={-{Stealth[length=2mm,width=1.4mm]}, line width=.5pt},
        hardness/.style={axiom, draw=blue!60!black,very thick, dotted, line width=.8pt},
    ]
        \node[positive, label={above:\texttt{HAVOC}}] (dh) at (-3.15,0) {D'Hondt\\extension};
        \node[positive, label={above:\texttt{SIFT}}]
    (jr) at (-1.05,0) {Justified\\ representation};
        \node[negative] (pr) at (1.05,0) {Perfect\\representation};
        \node[negative] (lp) at (3.15,0) {Laminar\\proportionality};

        \node[hardness] (oto) at (0,-1.25) {One-to-one\\representation};

        \draw[implies] (jr) -- (oto);
        \draw[implies] (dh) -- (oto);
        \draw[implies] (pr) -- (oto);
        \draw[implies] (lp) -- (oto);
    \end{tikzpicture}
    \caption{Proportionality axioms considered in this work. An arrow from $X$ to $Y$ indicates that $X$ implies~$Y$. 
    The axiom with a blue dotted box is not satisfied by any consistent, polynomial-time computable, neutral rule, under standard complexity assumptions.
    Each axiom with a solid green border is satisfied by a consistent, polynomial-time computable, non-neutral rule, named above the box.
    Axioms with dashed red borders are incompatible with consistency. 
    }
    \label{fig:proportionality-axioms}
\end{figure}
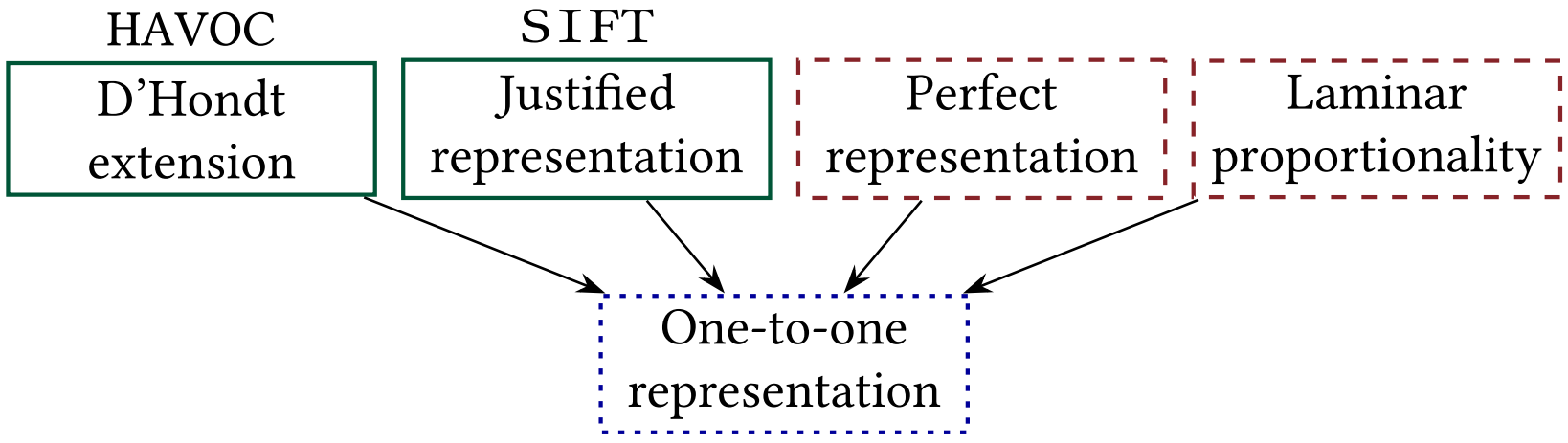

\Cref{fig:proportionality-axioms} summarizes our results. Overall, our work contributes to the understanding of the limits of proportionality in ABC elections. Proportionality is known to conflict with strategyproofness~\citep{pet:c:proportionality-and-strategyproofness-in-multiwinner-elections,lac-sko:c:approval-based-multi-winner-rules-and-strategic-voting,del-dem-ebe-isr-led:c:strategyproofness-and-proportionality-in-party-approval-multiwinner-elections}, with support monotonicity~\citep{san-fis:c:monotonicity-axioms-in-approval-based-multi-winner-voting-rules}, and with welfarism~\citep{pet-sko:c:proportionality-and-the-limits-of-welfarism}; moreover, combining it with Pareto optimality is computationally hard~\citep{don:t:jointly-satisfying-pareto-optimality-and-justified-representation-is-np-hard}. Our results establish how consistency fits into this picture: while consistency is known to be compatible with proportionality (as PAV shows), combining the two in polynomial time requires giving up neutrality unless $\cc{P}=\NP$, and for some proportionality notions the combination is impossible altogether.

\section{Preliminaries}
\label{sec:prelims}

An approval-based committee (ABC) \emph{election} consists of a set~$\C$ of~$m$ \emph{candidates}, a set~$\V$ of~$n\geq 1$ \emph{voters}, a target \emph{committee size}~$k\in[m]$, where $[m] = \{1,\ldots,m\}$, and an \emph{approval profile}~$A=(A_v)_{v\in\V}$, where~$A_v\subseteq\C$ is the set of candidates approved by voter~$v \in V$. An (ABC) \emph{rule}~$\R$ maps each election to a non-empty set~$\R(A,k)$ of winning committees, where each~$W\in\R(A,k)$ is a subset of~$\C$ with~$|W|= k$.

\subsection{Structural Axioms}

In what follows, we provide the formal definitions of the consistency and neutrality axioms. Recall that consistency requires that, whenever two disjoint electorates have a winning committee in common, the committees winning in the combined election are exactly those winning in both.\looseness-1

\begin{definition}
    An ABC rule~$\R$ is \emph{consistent} if, for every pair of profiles
    $A,A'$ and committee size~$k$,
    $\R(A,k)\cap\R(A',k)\neq\emptyset$ implies
    $\R(A+A',k)=\R(A,k)\cap\R(A',k)$, where $A+A'$ denotes the profile that arises from the concatenation of $A$ with $A'$.\looseness-1
\end{definition}

Neutrality requires that the rule's outcome not depend on the particular candidates' identities.

\begin{definition}
    An ABC rule~$\R$ is \emph{neutral} if, for every permutation~$\pi$
    of~$\C$, every profile~$A$, and every committee size~$k$,
    $\R(\pi(A),k)=\{\pi(W):W\in\R(A,k)\}$,
    where $\pi(W)=\{\pi(c):c\in W\}$ and $\pi(A)$ is obtained
    by applying~$\pi$ to every ballot in~$A$.
\end{definition}

In our negative results, we will use a weaker form of neutrality. Rather than requiring symmetry under every renaming of the candidates, it only requires that candidates approved by exactly the same voters be interchangeable in winning committees. 

\begin{definition}
An ABC rule~$\R$ satisfies \emph{equal treatment of identical
candidates} if, for every profile~$A$, every committee size~$k$,
and every pair of candidates~$a,b$ approved by exactly the same
voters under $A$, every committee~$W\in\R(A,k)$ containing~$a$ but not~$b$
satisfies $(W\setminus\{a\})\cup\{b\}\in\R(A,k)$.
\end{definition}

Finally, we formally show that equal treatment of identical candidates is indeed weaker than neutrality.

\begin{lemma}\label{lem:neutral-identical}
    Neutrality implies equal treatment of identical candidates.
\end{lemma}
\begin{proof}
    Let~$a$ and~$b$ be approved by the same voters and let~$\pi$ exchange them, fixing all other candidates. Then~$\pi(A)=A$, so neutrality gives~$\R(A,k)=\pi(\R(A,k))$. In particular, whenever~$W$ wins and contains~$a$ but not~$b$, so does~$\pi(W)=(W\setminus\{a\})\cup\{b\}$.
\end{proof}

\subsection{Proportionality Axioms}
We begin by presenting two standard ways of formalizing proportional representation.
The first, \emph{D'Hondt extension}, requires a rule to reproduce
the D'Hondt seat allocations~\citep{dho:b:dhondt-method} in \emph{party-list elections}, i.e., in elections
where the approval sets of any two voters are either identical
or disjoint~\citep{bri-las-sko:j:multiwinner-approval-rules-as-apportionment-methods}.
The distinct approval sets are called \emph{parties}, and a candidate approved by nobody belongs to no party.
The D'Hondt method allocates seats to parties one at a time.
Starting with no seats assigned, it awards each next seat to
a party~$j$ maximizing $n_j/(s_j+1)$, where~$n_j$ is its number
of votes and~$s_j$ its current number of seats. The process
continues until all~$k$ seats have been allocated.
We consider all possible resolutions of ties.

\begin{definition}
\label{def:d'hondt}
An ABC rule~$\R$ \emph{extends D'Hondt} if, for every committee
size~$k$ and every profile~$A$ of a party-list election with parties
$C_1,\ldots,C_p$, each containing at least~$k$ candidates,
the set of seat allocations
$\{(|W\cap C_1|,\ldots,|W\cap C_p|):W\in\R(A,k)\}$
is exactly the set of allocations produced by the D'Hondt method.
\end{definition}

Following \citet{bri-las-sko:j:multiwinner-approval-rules-as-apportionment-methods}, \Cref{def:d'hondt} requires the winning committees to realize all and only the D'Hondt seat allocations, and the rule remains free to choose which candidates fill each party's seats. \citet{lac-sko:j:consistent-approval-based-multi-winner-rules} impose a stronger requirement, under which every committee realizing a D'Hondt allocation must win. For neutral rules, the two requirements coincide, since any two committees with the same seat allocation differ by a permutation of the candidates that leaves a party-list profile unchanged.

For non-neutral rules, the two requirements differ, and so does what can be achieved. HAVOC satisfies the first requirement (\Cref{thm:havoc-main}) but not the second. In contrast, our hardness results hold for every consistent rule satisfying the second requirement, without any symmetry assumption (\Cref{cor:strong-dhondt}).

The other main proportionality axiom that our work examines, \emph{justified representation} (JR), applies to
arbitrary ABC elections and requires that every sufficiently
large group of voters who approve a common candidate has at
least one member who approves an elected candidate~\citep{azi-bri-con-elk-fre-wal:j:justified-representation-in-approval-based-committee-voting}.

\begin{definition}A group~$S\subseteq\V$ is \emph{1-cohesive} if
$|S|\geq \nicefrac{n}{k}$ and
$\bigcap_{v\in S}A_v\neq\emptyset$.
A committee~$W$ satisfies \emph{justified representation (JR)} if every
1-cohesive group contains a represented voter, i.e., a voter~$v$ such that
$A_v\cap W\neq\emptyset$.
An ABC rule satisfies JR if all its winning committees satisfy JR.
\end{definition}

Two further established proportionality notions are perfect representation~\citep{san-elk-lac-fer-fis-bas-sko:j:proportional-justified-representation} and laminar proportionality~\citep{pet-sko:c:proportionality-and-the-limits-of-welfarism}. For the latter, we use the stronger formulation of \citet{los-chr-gro:c:proportional-budget-allocations}, which additionally admits instances with zero seats. We give the formal definitions below.

\begin{definition}
A size-$k$ committee~$W$ provides \emph{perfect representation}
for~$A$ if each voter can be assigned to an approved member
of~$W$, with each member assigned exactly~$\nicefrac{n}{k}$ voters.
An ABC rule~$\R$ satisfies \emph{perfect representation} if,
for every profile~$A$ and every committee size~$k$, whenever
a committee providing perfect representation exists, every
$W\in\R(A,k)$ provides perfect representation.
\end{definition}

\begin{definition}
For a nonempty profile $A=(A_v)_{v\in V}$ and a candidate~$c$, write
$A^{-c}=(A_v\setminus\{c\})_{v\in V}$.
Laminar instances and their laminar proportional committees are
defined recursively as follows, allowing nonnegative integer
seat counts.

\begin{enumerate}[topsep=0pt,noitemsep,label=(\roman*)]
\item If all voters approve the same set $D$ and $|D|\ge k$,
then $(A,k)$ is laminar. Its laminar proportional committees
are all size-$k$ subsets of $D$.

\item If $k\ge1$, a candidate $c$ is approved by every voter,
$A^{-c}$ is not unanimous, and $(A^{-c},k-1)$ is laminar,
then $(A,k)$ is laminar. Every committee $W'\cup\{c\}$,
where $W'$ is laminar proportional for $(A^{-c},k-1)$,
is laminar proportional for $(A,k)$.

\item Suppose $A=A^1+A^2$, where $A^1,A^2$ have nonempty,
disjoint electorates $V_1,V_2$ and no candidate is approved
in both~$A^1$ and~$A^2$.
If $(A^1,k_1)$ and $(A^2,k_2)$ are laminar,
$k_1+k_2=k$, and $|V_1|k_2=|V_2|k_1$, then $(A,k)$
is laminar. Its laminar proportional committees are the unions
$W_1\cup W_2$, where each $W_j$ is laminar proportional
for $(A^j,k_j)$.
\end{enumerate}

Only instances and committees obtained by this recursion are
laminar and laminar proportional, respectively. Empty approval
sets are allowed, and a laminar instance with zero seats has
the unique laminar proportional committee~$\emptyset$.
An ABC rule satisfies \emph{laminar proportionality} if every
winning committee on every laminar instance is laminar proportional.
\end{definition}

We conclude by introducing one final proportionality axiom, \emph{one-to-one representation}, which is weaker than all four axioms defined above. We establish our intractability results for this axiom, thereby obtaining hardness for all stronger proportionality axioms as an immediate corollary.

Imagine an election with as many seats as there are voters, in which each voter approves at least~$k$ candidates and the approval sets are pairwise disjoint. Arguably, in such an election, any reasonable notion of proportionality should force any winning committee to contain at least one approved candidate for every voter. This is the only requirement our axiom imposes. 
See \Cref{fig:one-to-one} for an illustration of an election where the axiom applies and its implications for the winning committee.

\begin{figure}[t]
    \centering
    \setlength{\tabcolsep}{3.5pt}
    \renewcommand{\arraystretch}{1.2}
    \newcommand{\yes}{$\checkmark$}
    \newcommand{\win}{\cellcolor{winnergold!80}$\checkmark$}
    \begin{tabular}{l!{\hspace{3pt}}ccc!{\hspace{5pt}}cccc!{\hspace{5pt}}ccc}
        \toprule
              & \cellcolor{red!5}~$c_1$ & \cellcolor{red!5}~$c_2$ & \cellcolor{red!30}$c_3$ 
              & \cellcolor{blue!5}~$c_4$ & \cellcolor{blue!5}~$c_5$ & \cellcolor{blue!30}$c_6$ & \cellcolor{blue!5}~$c_7$ 
              & \cellcolor{winnergold!80}$c_8$ & \cellcolor{winnergold!10}$c_9$ & \cellcolor{winnergold!10}$c_{10}$ \\
        \midrule
        \cellcolor{red!30}$v_1$ 
            & \cellcolor{red!5}\yes  & \cellcolor{red!5}\yes  & \cellcolor{red!30}\yes  
            & \cellcolor{blue!5}      & \cellcolor{blue!5}      & \cellcolor{blue!5}      & \cellcolor{blue!5}      
            &\cellcolor{winnergold!10}       & \cellcolor{winnergold!10}      & \cellcolor{winnergold!10}          
        \\
        \cellcolor{blue!30}$v_2$ 
            & \cellcolor{red!5}      & \cellcolor{red!5}       & \cellcolor{red!5}       
            & \cellcolor{blue!5}\yes  & \cellcolor{blue!5}\yes  & \cellcolor{blue!30}\yes  & \cellcolor{blue!5}\yes  
            &\cellcolor{winnergold!10}       & \cellcolor{winnergold!10}      & \cellcolor{winnergold!10}        
        \\
        \cellcolor{winnergold!80}$v_3$ 
            & \cellcolor{red!5}      & \cellcolor{red!5}       & \cellcolor{red!5}   
            & \cellcolor{blue!5}      & \cellcolor{blue!5}      & \cellcolor{blue!5}      & \cellcolor{blue!5}         
            & \cellcolor{winnergold!80}\yes  & \cellcolor{winnergold!10}\yes  & \cellcolor{winnergold!10}\yes     \\
        \bottomrule
    \end{tabular}
    \caption{A profile to which one-to-one representation applies, with~$n = k = 3$: the approval sets of the voters are pairwise disjoint, and each contains at least~$k$ candidates. The axiom requires every winning committee to contain an approved candidate of every voter, as, e.g., the committee~$W = \{c_3, c_6, c_8\}$ (highlighted) does.}
    \label{fig:one-to-one}
\end{figure}

\begin{definition}
    An ABC rule~$\R$ satisfies \emph{one-to-one representation} if, for every committee size~$k$ and every profile~$A$ with~$n = k$ voters whose approval sets are pairwise disjoint and each contains at least~$k$ candidates, every committee~$W \in \R(A, k)$ contains a candidate from~$A_v$ for every~$v\in\V$.
\end{definition}

\begin{lemma}\label{lem:individualRepresentationImplied}
    One-to-one representation is implied by D'Hondt extension,
    justified representation, perfect representation, and laminar proportionality.
\end{lemma}
\begin{proof}
    Let~$A$ be a profile as in the definition of one-to-one representation and let~$W\in\R(A,k)$.

    \proofsubparagraph{D'Hondt extension.} Since the approval sets of the voters are pairwise disjoint,~$A$ is a party-list profile in which every voter forms a party of their own. There are~$k$ parties, each with one voter and at least~$k$ candidates. Thus, all quotients are of the form~$\nicefrac{1}{r}$ for~$r\in[k]$. The~$k$ largest quotients are the~$k$ quotients with~$r=1$, which strictly exceed all others, so the only D'Hondt allocation is~$(1,\ldots,1)$, and~$W$ has to contain one candidate from every party.

    \proofsubparagraph{JR.} Every voter alone forms a group of size~$1=\nicefrac{n}{k}$ that commonly approves a candidate, since their approval set is nonempty. Thus, JR requires that~$W$ contains a candidate approved by this voter, which is exactly what one-to-one representation requires.

    \proofsubparagraph{Perfect representation.} Choosing one approved candidate for every voter yields~$k$ distinct candidates, because the approval sets are pairwise disjoint, and the resulting committee provides perfect representation. Hence a perfect representation exists, so~$W$ has to provide one, and every committee providing perfect representation of~$A$ contains an approved candidate of every voter.\looseness-1

    \proofsubparagraph{Laminar proportionality.} The profile~$A$ is laminar: it is the union of~$k$ unanimous single-voter profiles~$(A_v, 1)$,~$v\in\V$, over pairwise disjoint candidate sets; every part has one voter and one seat, so the ratio of voters to seats is~$1$ in every part and in every intermediate union. A laminar proportional committee for a union is the union of laminar proportional committees of the parts, and a laminar proportional committee for a unanimous single-voter profile with one seat consists of one candidate from~$A_v$. Hence, every laminar proportional committee, and thus every winning committee of a rule satisfying laminar proportionality, contains an approved candidate of every voter.
\end{proof}

Consequently, one-to-one representation is also implied by every axiom that implies the ones from the statement of \Cref{lem:individualRepresentationImplied}, including all strengthenings of JR, such as PJR~\citep{san-elk-lac-fer-fis-bas-sko:j:proportional-justified-representation}, EJR~\citep{azi-bri-con-elk-fre-wal:j:justified-representation-in-approval-based-committee-voting}, and FJR~\citep{pet-pie-sko:c:proportional-participatory-budgeting-with-additive-utilities}.

\section{Computational Barrier of Consistent, Neutral, and Proportional Rules}
\label{sec:neg}

In this section, we show that consistency, equal treatment of identical candidates (a weakening of neutrality), and one-to-one representation (a basic form of proportionality) cannot be combined with computational tractability under standard complexity assumptions. For a fixed rule \R, we consider two computational problems: \Winner asks for a winning committee given an election (\Cref{sec:compute}), while \Verify asks whether a given committee
wins in that election (\Cref{sec:verify}).\looseness-1

\subsection{Computing Winning Committees}
\label{sec:compute}
Let~$\R$ be an ABC rule. In the \Winner problem, we are given an election~$(\C,\V,A,k)$, and the task is to find some winning committee~$W \in \R( A, k )$.
This is a total search problem, as every rule returns at least one committee on every input. It may also have many solutions, since we consider irresolute rules.

A search problem is a relation between instances and solutions. It belongs to the class \FNP if, given an instance
and a proposed solution, one can check in polynomial time whether
the solution is valid, and every solution is of polynomial size. A \emph{polynomial-time reduction} from a search problem~$S$ to a search problem~$S'$ consists of two polynomial-time computable functions~$f$ and~$g$ such that, for every instance~$I$ of~$S$ and every correct output~$y$ for~$f(I)$ under~$S'$, the value~$g(I,y)$ is a correct output for~$I$ under~$S$. Here, a \emph{correct output} for an instance is one of its solutions if a solution exists, and~$\bot$ otherwise. A search problem is \FNPh if every problem in \FNP reduces to it; we refer to the work of \citet{pap:b:computational-complexity} for details. Crucially, \FNPh problems do not admit polynomial-time algorithms unless~$\poly=\NP$.

To show computational intractability of the \Winner problem, we reduce from the search version of \probName{3-Dimensional Matching}, which we call \probName{Search 3-Dimensional Matching}. The input consists of three pairwise disjoint sets~$X$,~$Y$, and~$Z$, each of size exactly~$q$, together with a set~$T \subseteq X \times Y \times Z$. A \emph{perfect matching} is a set~$M \subseteq T$ of~$q$ triples such that every element of~$X \cup Y \cup Z$ appears in exactly one triple of~$M$. The problem asks to output a perfect matching~$M$, or~$\bot$ if none exists. \probName{Search 3-Dimensional Matching} is \FNPh, because the textbook reduction from \probName{3-SAT} to \probName{3-Dimensional Matching}~\citep{gar-joh:b:computers-and-intractability} maps every perfect matching back to a satisfying assignment in polynomial time.

Before we present the formal proof, we give a high-level idea behind the reduction to illustrate the role of the axioms in the proof. Let~$\mathcal{I}$ be an instance of \probName{Search 3-Dimensional Matching}. The constructed instance of \Winner contains a group of candidates for every triple of~$\mathcal{I}$ and uses~$k=q$. We build three profiles~$A_X$,~$A_Y$, and~$A_Z$, where~$A_X$ contains one voter for every element~$x\in X$, and this voter approves all candidates corresponding to triples containing~$x$;~$A_Y$ and~$A_Z$ are defined analogously. By one-to-one representation and equal treatment of identical candidates,~$\R(A_X,k)$ consists of exactly those committees that represent every voter of~$A_X$ exactly once; the same holds for~$A_Y$ and~$A_Z$. Finally, consider~$A = A_X + A_Y + A_Z$. If some committee wins in all three profiles, then consistency forces~$\R(A,k)$ to consist of \emph{exactly} the committees winning in all three. Each such committee represents every voter of~$A_X$,~$A_Y$, and~$A_Z$ exactly once and thus corresponds to a perfect matching of~$\mathcal{I}$. Hence, whenever a perfect matching exists, every winning committee of~$A$ encodes one.

\begin{theorem}\label{thm:search}
    Let~$\R$ be an ABC rule satisfying consistency, equal treatment of identical candidates, and one-to-one representation. Then \Winner is \FNPh and hence, unless~$\poly = \NP$, %
    there is no polynomial-time algorithm that, given a profile~$A$ and a committee size~$k$, outputs some~$W \in \R( A, k )$. This holds even if each candidate is supported by exactly three voters.
\end{theorem}
\begin{proof}
    We give a polynomial-time reduction from \probName{Search 3-Dimensional Matching} to \Winner. Let~$\mathcal{I} = (X,Y,Z,T)$ be an instance of \probName{Search 3-Dimensional Matching} with~$|X|=|Y|=|Z| = q \geq 1$, and call every~$u \in X \cup Y \cup Z$ an \emph{element}. If some element appears in no triple~$t\in T$, then~$\mathcal{I}$ has no perfect matching; in this case, the reduction outputs an arbitrary fixed instance of \Winner, and every solution is mapped to~$\bot$. Hence, we assume in the following that each element appears in at least one triple.

    \proofsubparagraph{Construction.} First, we construct the set of candidates. For each triple~$t\in T$, we create~$q$ \emph{triple-candidates}~$t^1,\ldots,t^q$, which we call the \emph{copies} of~$t$. We denote the set of all~$q\cdot |T|$ triple-candidates by~$\C$. For every~$x\in X$, we set
    \[
        C_x = \{ t^\ell : t \in T \text{ contains } x \text{ and } \ell \in [q] \},
    \]
    and we define the sets~$C_y$ for all~$y \in Y$ and~$C_z$ for all~$z\in Z$ analogously. Since every triple contains exactly one element of~$X$, the sets~$C_x$,~$x\in X$, partition~$\C$; the same holds for the sets~$C_y$,~$y \in Y$, and for the sets~$C_z$,~$z\in Z$. Moreover, each~$C_x$ contains at least~$q$ candidates, because every element appears in at least one triple and every triple has~$q$ copies.

    We construct three profiles over~$\C$. The profile~$A_X$ has one voter for every element~$x\in X$, and this voter approves exactly~$C_x$, i.e.,~$A_X(x) = C_x$. The profiles~$A_Y$ and~$A_Z$ are defined analogously, and we set~$A = A_X + A_Y + A_Z$ to be their concatenation. To finalize the construction, we set~${k = q}$. Observe that each of~$A_X$,~$A_Y$, and~$A_Z$ has exactly~$q = k$ voters, that the approval sets within each of these profiles are pairwise disjoint, and that each voter approves at least~$q = k$ candidates. Hence, one-to-one representation applies to each of the three profiles. Moreover, the construction can clearly be done in polynomial time.

    \proofsubparagraph{Basic Properties.} Let~$W \subseteq \C$ be a committee of size~$k$. We say that~$W$ is a \emph{nice committee} for~$A_X$ if~$|W \cap C_x| = 1$ for every~$x\in X$. Nice committees for~$A_Y$ and~$A_Z$ are defined analogously, and we write~$\mathcal{S}_X$,~$\mathcal{S}_Y$, and~$\mathcal{S}_Z$ for the sets of nice committees for~$A_X$,~$A_Y$, and~$A_Z$, respectively. Moreover, we use
    \[
        \mathcal{T}(W) = \{ t \in T : t^\ell \in W \text{ for some } \ell\in[q] \}
    \]
    for the set of triples underlying a committee~$W$.

    First, we prove that any ABC rule satisfying equal treatment of identical candidates and one-to-one representation returns exactly the set of nice committees for each of the three profiles. We state the claim for~$A_X$ only; the same argument applies to~$A_Y$ and~$A_Z$.

    \begin{claim}\label{clm:niceCommittees}
        Let~$\R$ be an ABC rule satisfying equal treatment of identical candidates and one-to-one representation. Then, $\R( A_X, k ) = \mathcal{S}_X$.\looseness-1
    \end{claim}
    \begin{claimproof}
        Let~$W \in \R(A_X,k)$. By one-to-one representation, every voter approves one candidate in $W$, that is,~$|W \cap C_x| \geq 1$ for every~$x\in X$. Since the~$q$ sets~$C_x$ are pairwise disjoint and~$|W| = k = q$, all these inequalities hold with equality. Thus,~$W \in \mathcal{S}_X$.\looseness-1

        In the opposite direction, let~$W \in \mathcal{S}_X$. We fix any~$W^* \in \R( A_X, k )$, which exists because~$\R$ is an ABC rule, and let~$X = \{x_1,\ldots,x_q\}$. For~$i \in [q]$, let~$a_i$ and~$b_i$ be the unique candidates of~$W^*\cap C_{x_i}$ and~$W \cap C_{x_i}$, respectively. Both~$a_i$ and~$b_i$ are approved exactly by the voter~$x_i$. We set~$W_0 = W^*$ and, for every~$i\in [q]$,~$W_i = (W_{i-1} \setminus \{a_i\}) \cup \{b_i\}$, i.e.,~$W_i$ is obtained from~$W_{i-1}$ by replacing~$a_i$ with~$b_i$. By construction,~$W_{i-1}$ contains exactly one candidate of~$C_{x_i}$, namely~$a_i$. Hence, either~$a_i = b_i$ and~$W_i = W_{i-1}$, or~$a_i \in W_{i-1}$ and~$b_i \notin W_{i-1}$, in which case equal treatment of identical candidates guarantees that~$W_i \in \R(A_X,k)$ whenever~$W_{i-1} \in \R(A_X,k)$. By induction,~$W_i \in \R(A_X,k)$ for every~$i \in [q]$, and since~$W_q = W$, we obtain~$W \in \R(A_X,k)$.
    \end{claimproof}

    Next, we show that the intersection of the sets of nice committees contains exactly the committees corresponding to perfect matchings of~$\mathcal{I}$.

    \begin{claim}\label{clm:intersectionIffPerfectMatching}
        A committee~$W \subseteq \C$ of size~$k$ belongs to~$\mathcal{S}_X \cap \mathcal{S}_Y \cap \mathcal{S}_Z$ if and only if~$\mathcal{T}(W)$ is a perfect matching of~$\mathcal{I}$.
    \end{claim}
    \begin{claimproof}
        Let~$W \in \mathcal{S}_X \cap \mathcal{S}_Y \cap \mathcal{S}_Z$. No two candidates of~$W$ are copies of the same triple~$t = (x,y,z)$, since both would lie in~$C_x$. Hence,~$|\mathcal{T}(W)| = q$, and every~$x\in X$ occurs in exactly one triple of~$\mathcal{T}(W)$, namely in the triple corresponding to the unique candidate of~$W \cap C_x$. The same holds for every~$y \in Y$ and every~$z \in Z$, so~$\mathcal{T}(W)$ is a perfect matching of~$\mathcal{I}$.

        In the opposite direction, let~$\mathcal{T}(W)$ be a perfect matching. Then~$|\mathcal{T}(W)| = q = |W|$, so the candidates of~$W$ are copies of pairwise distinct triples. Consequently, for every~$x\in X$,~$|W \cap C_x|$ equals the number of triples of~$\mathcal{T}(W)$ containing~$x$, which is~$1$; the same holds for every~$y\in Y$ and every~$z\in Z$. Therefore,~$W \in \mathcal{S}_X \cap \mathcal{S}_Y \cap \mathcal{S}_Z$.
    \end{claimproof}

    Finally, we show that if~$\R$ additionally satisfies consistency and~$\mathcal{I}$ has a perfect matching, then~$\R$ returns exactly the set~$\mathcal{S}_X \cap \mathcal{S}_Y \cap \mathcal{S}_Z$ on the profile~$A$.

    \begin{claim}\label{clm:perfectMatchingImpliesIntersection}
        Let~$\R$ be an ABC rule satisfying consistency, equal treatment of identical candidates, and one-to-one representation. If~$\mathcal{I}$ has a perfect matching, then
        \[
            \R( A, k ) = \mathcal{S}_X \cap \mathcal{S}_Y \cap \mathcal{S}_Z\,.
        \]
    \end{claim}
    \begin{claimproof}
        Let~$M$ be a perfect matching of~$\mathcal{I}$ and~$W^* = \{ t^1 : t \in M \}$. Then~$|W^*| = q = k$ and~$\mathcal{T}(W^*) = M$, so~$W^* \in \mathcal{S}_X \cap \mathcal{S}_Y \cap \mathcal{S}_Z$ by \Cref{clm:intersectionIffPerfectMatching}, and by \Cref{clm:niceCommittees},~$W^*$ is winning in each of~$A_X$,~$A_Y$, and~$A_Z$. In particular,~$\R(A_X,k) \cap \R(A_Y,k) \neq \emptyset$, so consistency yields~$\R(A_X + A_Y, k) = \R(A_X,k) \cap \R(A_Y,k)$. This set contains~$W^*$, which is also in~$\R(A_Z,k)$, so applying consistency to~$A_X + A_Y$ and~$A_Z$ gives
        \begin{align*}
            \R(A,k)
                &= \R(A_X + A_Y, k) \cap \R(A_Z,k)
                \\
                &= \R(A_X,k) \cap \R(A_Y,k) \cap \R(A_Z,k)
                \\
                &= \mathcal{S}_X \cap \mathcal{S}_Y \cap \mathcal{S}_Z,
        \end{align*}
        where the last equality follows from \Cref{clm:niceCommittees}.
    \end{claimproof}

    Note that \Cref{clm:perfectMatchingImpliesIntersection} imposes no restriction on~$\R(A,k)$ whenever~$\mathcal{I}$ has no perfect matching; the set is nonempty, but the axioms do not determine it.

    \proofsubparagraph{Correctness.} The reduction maps~$\mathcal{I}$ to the instance~$(A,k)$ of \Winner. A solution~$W \in \R(A,k)$ is mapped back to~$\mathcal{T}(W)$ if~$W \in \mathcal{S}_X \cap \mathcal{S}_Y \cap \mathcal{S}_Z$, and to~$\bot$ otherwise; whether~$W$ belongs to~$\mathcal{S}_X \cap \mathcal{S}_Y \cap \mathcal{S}_Z$ can be checked in polynomial time. Since~$\R$ may be irresolute, we have to show that the result is a correct output for~$\mathcal{I}$ for every~$W \in \R(A,k)$.

    First, assume that~$\mathcal{I}$ has a perfect matching. Then, by \Cref{clm:perfectMatchingImpliesIntersection}, every~$W \in \R(A,k)$ belongs to~$\mathcal{S}_X \cap \mathcal{S}_Y \cap \mathcal{S}_Z$, so~$W$ is mapped to~$\mathcal{T}(W)$, which is a perfect matching of~$\mathcal{I}$ by \Cref{clm:intersectionIffPerfectMatching}.

    Now, assume that~$\mathcal{I}$ has no perfect matching. Then, by \Cref{clm:intersectionIffPerfectMatching},~$\mathcal{S}_X \cap \mathcal{S}_Y \cap \mathcal{S}_Z = \emptyset$, so every~$W \in \R(A,k)$ is mapped to~$\bot$, which is the correct output. This shows that \Winner is \FNPh.

    For the second statement of the theorem, observe that a polynomial-time algorithm for \Winner combined with the reduction above decides \probName{3-Dimensional Matching} in polynomial time. As \probName{3-Dimensional Matching} is \NPc, this implies~$\poly = \NP$.
\end{proof}

Combining \Cref{thm:search} with \Cref{lem:individualRepresentationImplied}, we obtain intractability for a wide range of standard proportionality axioms when combined with consistency and equal treatment of identical candidates or any strengthening thereof, including neutrality.

\begin{remark}
    PAV satisfies consistency and neutrality~\citep{lac-sko:j:consistent-approval-based-multi-winner-rules} as well as EJR~\citep{azi-bri-con-elk-fre-wal:j:justified-representation-in-approval-based-committee-voting}, and hence one-to-one representation. Moreover, a winning committee under PAV can be computed in polynomial time when every candidate has at most two supporters~\citep{las-sor:c:algorithms-for-structured-elections-under-thiele-voting-rules}. Thus, unless~$\poly=\NP$, \Cref{thm:search} meets the tractability bound exactly: polynomial-time winner computation under all these axioms is possible with at most two supporters per candidate, but impossible with three.
\end{remark}

\subsection{Verifying Winning Committees}
\label{sec:verify}
Now we turn our attention to the problem of verifying whether a given committee wins under a rule~$\R$ that satisfies the considered axioms. Formally, in the \Verify problem, we are given an election~$(\C,\V,A,k)$ together with a committee~$W \subseteq \C$ of size~$k$, and the question is whether~$W \in \R(A,k)$. 
Building upon the reduction used to prove \Cref{thm:search}, we show that, under standard complexity-theoretic assumptions, \Verify is computationally hard for any rule satisfying the desired axioms. 

\begin{theorem}\label{thm:verify}
Let~$\R$ be an ABC rule satisfying consistency, equal treatment
of identical candidates, and one-to-one representation.
Then, unless~$\NP=\coNP$, \Verify is not in~\NP and hence
cannot be solved in polynomial time.    %
This holds even if each candidate is supported by exactly three voters.
\end{theorem}
\begin{proof}
    Suppose that \Verify is in \NP. We show that the complement of \probName{3-Dimensional Matching} is in \NP as well, which, since \probName{3-Dimensional Matching} is \NPc, implies~$\NP = \coNP$. The second statement then follows because~$\poly \subseteq \NP$.

    Let~$\mathcal{I} = (X,Y,Z,T)$ be an instance of \probName{3-Dimensional Matching} with~$|X| = |Y| = |Z| = q \geq 1$. Without loss of generality, we assume that each element appears in at least one triple, as otherwise~$\mathcal{I}$ is a trivial no-instance and the element itself is a certificate. We construct the profile~$A$, the committee size~$k$, and the sets~$\mathcal{S}_X$,~$\mathcal{S}_Y$, and~$\mathcal{S}_Z$ exactly as in the proof of \Cref{thm:search}. We claim that~$\mathcal{I}$ has \emph{no} perfect matching if and only if there is~$W \in \R(A,k)$ with~$W \not\in \mathcal{S}_X \cap \mathcal{S}_Y \cap \mathcal{S}_Z$.

    If~$\mathcal{I}$ has no perfect matching, then, by \Cref{clm:intersectionIffPerfectMatching}, the intersection~$\mathcal{S}_X \cap \mathcal{S}_Y \cap \mathcal{S}_Z$ is empty, so every~$W \in \R(A,k)$ has the desired property, and at least one such~$W$ exists because~$\R$ is an ABC rule. If~$\mathcal{I}$ has a perfect matching, then~$\R(A,k) = \mathcal{S}_X \cap \mathcal{S}_Y \cap \mathcal{S}_Z$ by \Cref{clm:perfectMatchingImpliesIntersection}, so no such~$W$ exists.

    Consequently, a certificate that~$\mathcal{I}$ has no perfect matching consists of a committee~$W$ together with a certificate for~$W \in \R(A,k)$, which exists and can be checked in polynomial time because \Verify is in \NP by our assumption. The remaining condition~$W \not\in \mathcal{S}_X \cap \mathcal{S}_Y \cap \mathcal{S}_Z$ can be checked in polynomial time directly. Hence, the complement of \probName{3-Dimensional Matching} is in \NP, showing that~$\NP=\coNP$. %
\end{proof}
Again, \Cref{thm:verify}, together with \Cref{lem:individualRepresentationImplied}, implies the analogous result when one-to-one representation is replaced by any stronger proportionality notion.

The same reduction also covers the stronger form of D'Hondt extension discussed after \Cref{def:d'hondt}, and there it requires no symmetry assumption.

\begin{corollary}\label{cor:strong-dhondt}
    Let~$\R$ be a consistent ABC rule such that, on every party-list profile in which each party has at least~$k$ candidates, the winning committees are exactly the size-$k$ committees realizing a D'Hondt seat allocation. Then \Winner is \FNPh, and \Verify is not in~\NP unless~$\NP=\coNP$.
\end{corollary}
\begin{proof}
    The proofs of \Cref{thm:search,thm:verify} use equal treatment of identical candidates and one-to-one representation only in \Cref{clm:niceCommittees}, to obtain~$\R(A_X,k)=\mathcal{S}_X$ and its analogues for~$A_Y$ and~$A_Z$. Each of these is a party-list profile with~$q$ single-voter parties of at least~$k=q$ candidates, whose only D'Hondt allocation is~$(1,\ldots,1)$. The committees realizing it are exactly the nice committees, so the assumption on~$\R$ yields \Cref{clm:niceCommittees} directly.
\end{proof}

\Cref{thm:verify} not only shows that verifying whether a committee is winning is computationally hard in general, but it also sheds light on what types of rules can potentially satisfy the three axioms we seek, or stronger versions thereof. By \Cref{thm:verify}, the solutions of \Winner cannot be verified efficiently, unless~$\NP=\coNP$. Therefore, unless~$\NP=\coNP$, no rule satisfying the desired three axioms can define its winning committees by a polynomial-time checkable condition, such as being a local optimum of some score function or satisfying a given efficiently verifiable representation requirement. Membership in~$\R(A,k)$ cannot even be certified by short proofs that are checkable in polynomial time. Rules that maximize a scoring objective over all size-$k$
committees are the natural example of rules that avoid this obstacle: there, a committee wins if no committee has a higher score, which is a condition of \coNP type.

\section{Proportional, Consistent, and Tractable Non-Neutral Rules}\label{sec:positive}

The results of \Cref{sec:neg} motivate relaxing one of the axiomatic
requirements. PAV combines consistency with strong proportionality
guarantees (including JR and D'Hondt extension) at the cost of
tractability. MES offers tractability and strong proportionality (including JR and D'Hondt extension), but fails consistency. We explore a third option:
relaxing neutrality to combine consistency, proportionality, and
tractability. As discussed in \Cref{sec:intro}, non-neutral rules
are also natural in some applications. Under this relaxation we are able to provide positive results.
In \Cref{sec:d'h} we propose a rule that extends D'Hondt (HAVOC), and in \Cref{sec:JR} one satisfying JR (SIFT). In \Cref{sec:pr-lp} we establish incompatibility of perfect representation and laminar proportionality with consistency.

\subsection{A Consistent Rule Extending D'Hondt}
\label{sec:d'h}
We introduce \emph{Harmonic Approval Voting with Ordered Candidates (HAVOC)}, a polynomial-time computable rule that satisfies consistency and D'Hondt extension while failing neutrality. 
HAVOC uses a fixed strict ranking~$\ord$ over the candidates. For simplicity, we assume that this ranking is lexicographic, but it can also be defined in other ways, as long as it is deterministic, polynomial-time computable and depends only on the set of candidates and not on the input ballots or voters' identities. For example, it could be induced by some quality scores, priorities, or other characteristics of the candidates, but it should remain fixed for the same set of candidates.
Under HAVOC, each voter assigns harmonic scores to their approved candidates according to this ranking, and a score of~$0$ to every non-approved candidate. 
The scores are summed across voters, and every size-$k$ committee with maximum total score is declared winning. We present its pseudocode as \Cref{alg:havoc}, and an illustration follows.

\begin{algorithm}%
	\renewcommand{\algorithmicrequire}{\textbf{Input:}}
	\renewcommand{\algorithmicensure}{\textbf{Output:}}
    \caption{Harmonic Approval Voting with Ordered Candidates}
    \begin{algorithmic}[1]
        \REQUIRE a set of candidates~$\C$, a set of voters~$\V$, an approval profile~$A$, a committee size~$k$.
        \ENSURE a non-empty family of subsets of candidates, each of size~$k$.
        \STATE Compute a strict order over the candidates denoted by $\ord,$ e.g., lexicographic
        \STATE~$\score(c) \gets 0$ for every candidate~$c\in C$
        \FOR{each voter~$v\in \V$}
            \STATE Order the candidates in~$A_v$ as~$c_1,\ldots,c_\ell$ according to $\ord$
            \FOR{$j=1,\ldots,\ell$}
                \STATE~$\score(c_j) \gets \score(c_j) + \nicefrac{1}{j}$
            \ENDFOR
        \ENDFOR
        \STATE Return all size-$k$ committees~$W\subseteq\C$ maximizing~$\sum_{c\in W}\score(c)$.
    \end{algorithmic}
    \label{alg:havoc}
\end{algorithm}

\begin{example}\label{ex:havoc}
\makeatletter
\let\par\@@par
\parshape=0
\makeatother
\setlength{\intextsep}{3pt}

\begin{wrapfigure}{r}{0.42\linewidth}
    \centering
    \setlength{\tabcolsep}{6pt}
    \renewcommand{\arraystretch}{1.1}
    \begin{tabular}{@{}c
        >{\columncolor{examplegreen!13}}c
        >{\columncolor{examplegreen!13}}c c}
        \toprule
            & $a$ & $b$ & $c$ \\
        \midrule
        $v_1$ & $\checkmark$ & $\checkmark$ & \\
        $v_2$ & $\checkmark$ & & \\
        $v_3$ & & $\checkmark$ & \\
        $v_4$ & & & $\checkmark$ \\
        \bottomrule
    \end{tabular}
    \caption{Illustration of HAVOC with $a\succ b\succ c$ and $k=2$.
    Checkmarks indicate approvals. Shading indicates elected candidates.}
    \label{fig:havoc-example}
\end{wrapfigure}
Consider the election in \Cref{fig:havoc-example}, with three
candidates $a,b,c$, four voters $v_1,v_2,v_3,v_4$, and committee
size $k=2$. 
Fix the candidate order $a\succ b\succ c$.
HAVOC assigns points according to each candidate's position
among the candidates approved by a voter. For voter~$v_1$,
$a$ is the first approved candidate and $b$ is the second,
so they receive one point and $1/2$ point, respectively.
Each remaining voter approves only one candidate and therefore
assigns one point to it.
Adding these contributions gives $\score(a)=2$,
$\score(b)=3/2$, and $\score(c)=1$.
HAVOC selects size-$2$ committees with the highest total score.
Since $a$ and $b$ have the two highest scores, the unique
winning committee is $\{a,b\}$.\looseness-1
\end{example}

\begin{theorem}\label{thm:havoc-main}
    HAVOC is polynomial-time computable and satisfies consistency and D'Hondt extension. However, it violates equal treatment of identical candidates, and hence neutrality.
\end{theorem}
\begin{proof}
    \proofsubparagraph{Polynomial-time computation.}
    Given the ranking~$\ord$, build, in one pass over the ballots,
    the list~$L_c$ of supporters of each candidate~$c$, and initialize
    $s(c)=0$ and a counter~$r_v=0$ for every voter~$v$.
    Scan candidates in the order~$\ord$. For every~$v\in L_c$,
    increment~$r_v$ and add~$1/r_v$ to~$s(c)$.
    At this point,~$r_v$ is precisely the position of~$c$ among
    voter~$v$'s approved candidates.
    Each approval is processed once, for a total of
    $\Oh{\sum_{v\in\V}|A_v|+m}$ arithmetic operations.
    Linear-time selection of the~$k$ highest scores then gives
    a winning committee
    \citep{blu-flo-pra-riv-tar:j:time-bounds-for-selection}.
    If the ranking must first be obtained by sorting candidate identifiers,
    an additional~$\Oh{m\log m}$ term is needed.
    The rational scores have polynomially bounded bit length,
    so the rule is polynomial-time computable in the standard bit model.
    
    \proofsubparagraph{Consistency.}
    For a committee~$W$, let~$S_A(W)=\sum_{c\in W}s_A(c)$ be its
    total HAVOC score on profile~$A$.
    Since the ranking is fixed, scores are additive:
    $S_{A+B}(W)=S_A(W)+S_B(W)$.
    Suppose~$W^*$ wins in both~$A$ and~$B$.
    Then, for every size-$k$ committee~$W$, both differences
    $S_A(W^*)-S_A(W)$ and~$S_B(W^*)-S_B(W)$ are nonnegative;
    hence their sum is nonnegative, and~$W^*$ wins in~$A+B$.
    Moreover, if~$W$ wins in~$A+B$, then
    $S_{A+B}(W^*)-S_{A+B}(W)=0$, so both nonnegative
    differences vanish.
    Thus~$W$ wins in both~$A$ and~$B$, proving
    $\R(A+B,k)=\R(A,k)\cap\R(B,k)$.
    
    \proofsubparagraph{D'Hondt extension.}
    On a party-list profile, let~$c_{j,r}$ be the~$r$-th candidate
    of party~$j$ in the restriction of~$\ord$.
    Each of the~$n_j$ voters of party~$j$ assigns~$1/r$ to
    $c_{j,r}$, so~$s(c_{j,r})=n_j/r$.
    These are exactly the D'Hondt quotients, and choosing
    the~$k$ highest scores produces exactly the D'Hondt
    seat allocations, including all resolutions of ties.\looseness-1
    
    \proofsubparagraph{Violation of neutrality.}
    Take two candidates~$a\ord b$, one voter approving
    $\{a,b\}$, and~$k=1$.
    HAVOC gives~$a$ score~$1$ and~$b$ score~$\nicefrac12$,
    so only~$\{a\}$ wins.
    The two candidates are approved by the same voters, but replacing
    $a$ with~$b$ does not preserve winning status.
    Thus, even equal treatment of identical candidates fails.
\end{proof}

\begin{remark}
    D'Hondt belongs to the family of \emph{divisor apportionment
    methods}: it uses the divisor sequence~$d_r=r$~\citep{dho:b:dhondt-method}. More generally,
    a fixed nondecreasing sequence of positive divisors
    $d_1,d_2,\ldots$ defines a method that allocates the~$k$ seats
    using the~$k$ largest quotients~$n_j/d_r$, for~$j\in[p]$ and
    $r\in[k]$, considering all possible resolutions of ties.
    For example, Sainte-Lagu\"e uses~$d_r=2r-1$~\citep{sai:j:sainte-lague-method}.
    HAVOC adapts to any such method by assigning~$1/d_r$ points to each voter's~$r$-th approved candidate
    in the fixed order. The modified rule extends that method, while retaining consistency and (provided the divisors can be computed and compared efficiently) polynomial-time computability.
\end{remark}

Motivated by HAVOC, we introduce a family of rules that includes HAVOC and is based on an internal order~$\ord$ and the assignment of weights to approved candidates according to~$\ord$. 
Every rule in this family is consistent.\looseness-1

\begin{definition}
    Let~$\vec{w} = (w_1,w_2,\ldots)$ be a non-increasing sequence of non-negative weights with~$w_1 > 0$. A \emph{Fixed-Order Positional Scoring Rule}~$\R^{\vec{w}}$ induced by~$\vec{w}$ fixes a strict order~$\ord$ on the candidates and, for each voter, increases the (initially zero) score of the~$j$-th candidate of that voter's ballot under~$\ord$ by~$w_j$. The rule returns every size-$k$ committee of highest total score.
\end{definition}

Interestingly, as we show in the next theorem, HAVOC is the only Fixed-Order Positional Scoring Rule that extends D'Hondt, regardless of the requirement of consistency. For technical reasons, we say that two rules~$\R^{\vec{w}}$ and~$\R^{\vec{w}'}$ are \emph{different} if there exist a profile~$A$ and a committee size~$k$ such that~$\R^{\vec{w}}(A,k) \neq \R^{\vec{w}'}(A,k)$, where both rules use the same internal order~$\ord$. Note that~$\R^{\vec{w}}$ and~$\R^{\lambda\vec{w}}$ are not different for any~$\lambda > 0$, since multiplying all scores by a positive constant does not change the set of score-maximizing committees.

\begin{theorem}
    No Fixed-Order Positional Scoring Rule different from HAVOC satisfies D'Hondt extension.
\end{theorem}
\begin{proof}
  For the sake of contradiction, assume that there is a Fixed-Order Positional Scoring Rule~$\R^{\vec{w}}$ with~$\vec{w} = (w_1, w_2, \ldots)$ different from HAVOC that also satisfies it.
    We fix some~$r \geq 2$ and consider a party-list profile with two parties~$C_1$ and~$C_2$, each with exactly~$r$ candidates, where each party~$C_i$,~$i \in [2]$, is supported by~$n_i$ voters approving exactly~$C_i$, and let~$k = r$. Moreover, we set~$c_i^\top$ and~$c_i^\bot$ to be the candidates with the highest and the lowest score in~$C_i$,~$i \in [2]$, respectively. The score of~$c_i^\top$ is~$n_i \cdot w_1$ and the score of~$c_i^\bot$ is~$n_i \cdot w_r$. We distinguish two cases and argue about the behavior of~$\R^{\vec{w}}$ and about the conditions on~$\vec{w}$ these cases impose.

    \proofsubparagraph{Party~$C_1$ wins all seats.} Let~$n_1 > r \cdot n_2$. Then~$\nicefrac{n_1}{r} > n_2$, so all~$r$ quotients of~$C_1$ strictly exceed every quotient of~$C_2$, and selecting the~$r$ largest quotients selects exactly the quotients of~$C_1$, regardless of how ties are resolved. By D'Hondt extension, every winning committee thus consists of~$r$ candidates of~$C_1$ and no candidate of~$C_2$, and hence~$\R^{\vec{w}}(A, k) = \{C_1\}$. Now, suppose that~$n_1 \cdot w_r \leq n_2 \cdot w_1$. Then~$W' = (C_1 \setminus \{c_1^\bot\}) \cup \{c_2^\top\}$ has total score at least that of~$C_1$, which is maximum, so~$W'$ is winning as well. However,~$W'$ contains a candidate of~$C_2$, a contradiction. Hence,~$n_1 \cdot w_r > n_2 \cdot w_1$ whenever~$n_1 > r \cdot n_2$. Choosing~$n_2 = t$ and~$n_1 = rt + 1$ for an arbitrary~$t \geq 1$ gives~$(rt + 1) \cdot w_r > t \cdot w_1$. Dividing both sides by~$t$ and letting~$t \to \infty$, we obtain~$r \cdot w_r \geq w_1$.

    \proofsubparagraph{Party~$C_2$ wins at least one seat.} Let~$n_1 < r \cdot n_2$. Then~$n_2 > \nicefrac{n_1}{r}$, so the~$r$ quotients~$\nicefrac{n_1}{1}, \ldots, \nicefrac{n_1}{(r-1)}$ and~$\nicefrac{n_2}{1}$ all strictly exceed~$\nicefrac{n_1}{r}$. Consequently, the quotient~$\nicefrac{n_1}{r}$ is never among the~$r$ largest quotients, and by D'Hondt extension every winning committee contains at most~$r - 1$ candidates of~$C_1$; in particular,~$C_1$ is not winning. Suppose that~$n_1 \cdot w_r \geq n_2 \cdot w_1$. Then every candidate of~$C_1$ has score at least~$n_2 \cdot w_1$, which is the score of~$c_2^\top$ and hence at least the score of every candidate of~$C_2$. Thus, $C_1$ is a size-$r$ committee of maximum total score, so it is winning, a contradiction. Hence,~$n_2 \cdot w_1 > n_1 \cdot w_r$ whenever~$n_1 < r \cdot n_2$. Choosing~$n_2 = t$ and~$n_1 = rt - 1$ for an arbitrary~$t \geq 1$ gives~$t \cdot w_1 > (rt - 1) \cdot w_r$, and letting~$t \to \infty$ yields~$w_1 \geq r \cdot w_r$.

    \medskip
    The two cases together prove that~$\R^{\vec{w}}$ must satisfy~$w_r = \nicefrac{w_1}{r}$ for any~$r \geq 2$, so the rule is not different from HAVOC. This is a contradiction.
\end{proof}

We conclude by establishing limitations of the proportionality guarantees of every Fixed-Order Positional Scoring Rule, and hence of HAVOC, beyond the party-list setting. Achieving proportionality beyond this setting therefore requires alternative rules, which is precisely what we pursue in \Cref{sec:JR}.

\begin{theorem}\label{thm:havoc:violatesJR}
    No Fixed-Order Positional Scoring Rule~$\R^{\vec{w}}$ satisfies JR.%
\end{theorem}
\begin{proof}
    Let~$\R^{\vec{w}}$ be an arbitrary Fixed-Order Positional Scoring Rule, and let~$\score(c)$ be the score of candidate~$c\in\C$ under~$\R^{\vec{w}}$.
We distinguish two cases.

First, let~$w_2 > 0$. For~$g = \max\{2,\lceil \nicefrac{w_1}{w_2} \rceil \}$, we construct an instance with~$n = 2g$ voters~$v_1,\ldots,v_{2g}$,~$g + 3$ candidates~$p_1,\ldots,p_g,c,d,e$, and~$k = 2$. The preferences are as follows: Each voter~$v_i$,~$i\in [g]$, approves~$\{p_i,c\}$, and every~$v_i$,~$i\in[g+1,2g]$, approves~$\{d,e\}$. We assume that~$p_i \ord c$ for every~$i\in[g]$ and that~$d \ord e$, which is without loss of generality, as we can always rename the candidates. Observe that~$\score(d) = g \cdot w_1$,~$\score(e) = \score(c) = g \cdot w_2$, and~$\score(p_i) = w_1$ for every~$i\in[g]$. Moreover,~$g \cdot w_1 \geq g \cdot w_2 \geq w_1$ by the choice of~$g$. Hence, every candidate other than~$d$ has score at most~$g \cdot w_2$, so no committee has total score more than~$g \cdot w_1 + g \cdot w_2$. Clearly,~$\{d,e\}$ reaches this value, so it is a winning committee. However, the group~$\{v_1,\ldots,v_g\}$ has size~$\nicefrac{n}{k}$ and all of its members approve~$c$, so it is~$1$-cohesive, but none of its members approves~$d$ or~$e$. Hence,~$\R^{\vec{w}}$ violates JR.\looseness-1

    Second, let~$w_2 = 0$, hence,~$\vec{w} = (w_1,0,0,\ldots)$ with~$w_1 > 0$. We consider an instance with~$n = 8$ voters and~$k = 2$:
    \begin{itemize}
        \item~$v_i$,~$i\in[4]$, approves~$\{p_i,c\}$, where~$p_i \ord c$;
        \item~$v_5$ and~$v_6$ approve~$\{d_1,e\}$, where~$d_1 \ord e$; and
        \item~$v_7$ and~$v_8$ approve~$\{d_2,e\}$, where~$d_2 \ord e$.
    \end{itemize}
    The scores of our candidates are~$\score(d_1) = \score(d_2) = 2w_1$, and~$\score(p_i) = w_1$, and all the remaining candidates have score zero. Clearly,~$\{d_1,d_2\}$ is the unique winning committee. At the same time, the group~$\{v_1,\ldots,v_4\}$ is~$1$-cohesive and has no representation in~$\{d_1,d_2\}$, so the rule violates~JR.
\end{proof}

\subsection{A Consistent Rule Satisfying JR}
\label{sec:JR}

For JR, the role that PAV plays for D'Hondt extension is played by the approval-based Chamberlin--Courant rule (CC)~\citep{cha-cou:j:representative-deliberations-and-representative-decisions}. It is neutral and consistent~\citep{lac-sko:j:consistent-approval-based-multi-winner-rules} and satisfies JR~\citep{azi-bri-con-elk-fre-wal:j:justified-representation-in-approval-based-committee-voting}, but is \NPh to compute~\citep{pro-ros-zoh:j:on-the-complexity-of-achieving-proportional-representation}.

A fixed order over the candidates, which a rule can introduce and make use of, as HAVOC does, also allows us to obtain JR while retaining consistency and polynomial-time computability, at the cost of neutrality. We achieve this with the \emph{Sequential Inclusion by Fixed Threshold (SIFT)} rule.
The rule processes candidates sequentially according to a fixed order~$\ord$. Again, for simplicity, we assume that~$\ord$ is lexicographic, but it can be any polynomial-time computable order based solely on the characteristics of the candidate set~$\C$, independently of the input ballots and voters' identities, similarly to HAVOC.
Initially, all voters are considered unrepresented. As candidates are processed, a candidate is selected whenever at least~$\nicefrac{n}{k}$ of their supporters are currently unrepresented, and, once a candidate is selected, all their supporters are marked as represented. If fewer than~$k$ candidates have been selected after all candidates have been processed, the committee is completed by adding the last unelected candidates in~$\ord$ until it reaches size~$k$.

\citet{do-her-lan-sko:c:online-approval-committee-elections} proposed a rule for online committee elections that satisfies PJR. Fixing the order independently of the profile and candidate arrivals yields a promising non-neutral rule, but it fails consistency and thus cannot be used directly for our purposes. SIFT is inspired by this approach but uses a simpler selection criterion to preserve consistency while still achieving JR. It is also closely related to \(1\)-GreedyAV introduced by \citet{azi-bri-con-elk-fre-wal:j:justified-representation-in-approval-based-committee-voting}; unlike that formulation, however, SIFT explicitly fixes both the candidate-processing order and a completion step, which are crucial for the consistency guarantee. We present the pseudocode of SIFT as \Cref{alg:sift}, and an illustration follows.

\begin{example}
\makeatletter
\let\par\@@par
\parshape=0
\makeatother
\setlength{\intextsep}{3pt}

\begin{wrapfigure}{r}{0.42\linewidth}
    \centering
    \setlength{\tabcolsep}{6pt}
    \renewcommand{\arraystretch}{1.1}
    \begin{tabular}{@{}c
        >{\columncolor{examplegreen!13}}c c
        >{\columncolor{examplegreen!13}[\tabcolsep][\tabcolsep]}c}
        \toprule
            & $a$ & $b$ & $c$ \\
        \midrule
        $v_1$ & $\checkmark$ & $\checkmark$ & \\
        $v_2$ & $\checkmark$ & & \\
        $v_3$ & & $\checkmark$ & \\
        $v_4$ & & & $\checkmark$ \\
        \bottomrule
    \end{tabular}
    \caption{Illustration of SIFT on the election from \Cref{ex:havoc}, with $a\succ b\succ c$ and $k=2$.
    Checkmarks indicate approvals. Shading indicates elected candidates.}
    \label{fig:sift-example}
\end{wrapfigure}
Consider the election from \Cref{ex:havoc},
illustrated in \Cref{fig:sift-example}.
Recall that $k=2$ and $a\succ b \succ c$.
SIFT first considers candidates in the fixed order.
A candidate is selected if at least $n/k=2$ of its
supporters approve
no candidate selected so far. Initially, the committee is
empty.
Candidate~$a$ has two unrepresented supporters, $v_1$ and $v_2$,
so it is selected. Both voters are now represented by $a$.
Next, $b$ is considered. Its supporters are $v_1$ and $v_3$,
but $v_1$ is already represented, so only $v_3$ counts towards
the threshold. Thus, $b$ is skipped.
Candidate~$c$ has only one supporter, $v_4$, and is also skipped.
The first pass therefore selects only $a$.
To fill the remaining seat, SIFT considers unelected candidates in
reverse order, i.e., first $c$ and then $b$.
It therefore adds $c$ and stops, yielding the committee
$\{a,c\}$.
\end{example}

\begin{algorithm}%
	\renewcommand{\algorithmicrequire}{\textbf{Input:}}
	\renewcommand{\algorithmicensure}{\textbf{Output:}}
    \caption{Sequential Inclusion by Fixed Threshold}
    \begin{algorithmic}[1]
        \REQUIRE a set of candidates~$\C$, a set of voters~$\V$, an approval profile~$A$, a committee size~$k$.
        \ENSURE a winning committee~$W\subseteq C$,~$|W|= k$.
        \STATE~$W\gets\emptyset$,~$U\gets \V$
        \FOR{each candidate~$c\in\C$, in the order~$\ord$}
            \IF{$|\{v\in U:c\in A_v\}|\geq \nicefrac{n}{k}$}
                \STATE~$W\gets W\cup\{c\}$
                \STATE~$U\gets U\setminus\{v\in U:c\in A_v\}$
            \ENDIF
        \ENDFOR
        \FOR{each unelected candidate~$c$, in reverse order}
            \IF{$|W|<k$}
                \STATE~$W\gets W\cup\{c\}$
            \ENDIF
        \ENDFOR
        \STATE \textbf{Return}~$W$
    \end{algorithmic}
    \label{alg:sift}
\end{algorithm}

\begin{theorem}\label{thm:jr-main}
    SIFT is polynomial-time computable and satisfies consistency and JR. However, it violates equal treatment of identical candidates, and hence neutrality.
\end{theorem}
\begin{proof}
    Each candidate selected in the greedy phase represents at least
    $\nicefrac{n}{k}$ previously unrepresented voters. These sets of
    voters are disjoint, so at most~$k$ candidates are selected;
    completion therefore yields a committee of size exactly~$k$. The rule is
    polynomial-time computable, since the candidates are scanned at most twice and the
    represented voters can be maintained in polynomial time.
    
    For JR, suppose that a 1-cohesive group~$S$ remains entirely unrepresented
    in the final committee, and let~$c$ be a candidate approved by all voters
    in~$S$. When~$c$ was considered, all voters in~$S$ were unrepresented,
    so~$c$ had at least~$|S|\geq \nicefrac{n}{k}$ unrepresented supporters
    and would have been selected, a contradiction.
    
    For consistency, let profiles~$A$ and~$B$ return the same committee~$W$.
    If~$W=\C$, their union clearly returns~$W$. Otherwise, let~$d$
    be the last candidate in~$\ord$ not belonging to~$W$.
    In each of~$A$ and~$B$, every candidate preceding~$d$ that belongs to~$W$
    was selected in the greedy phase: if such a candidate had remained
    unelected, reverse-order completion would have selected~$d$ before it.
    Every candidate preceding or equal to~$d$ that is outside~$W$ was
    rejected in the greedy phase.
    Thus, in both profiles, the greedy decisions on every candidate up to and
    including~$d$ coincide. By induction along the fixed ranking, they also
    coincide in the union: provided all earlier decisions coincide, the
    unrepresented support of the current candidate and the quota are additive
    across the two electorates, so simultaneous acceptance or rejection is
    preserved. Consequently, every candidate before~$d$ belonging to~$W$ is
    selected in the union, and every candidate outside~$W$ up to~$d$ is
    rejected. All candidates after~$d$ belong to~$W$; hence subsequent greedy
    selections belong to~$W$, and reverse-order completion fills the remaining
    positions with exactly the other candidates of~$W$. The union therefore
    returns~$W$, proving consistency.\looseness-1
    
    Finally, equal treatment of identical candidates fails: for one voter approving~$\{a,b\}$,
    $k=1$, and~$a\ord b$, the rule selects~$a$; swapping
    $a$ and~$b$ in the profile leaves it unchanged but does not exchange
    its winner.
\end{proof}

If we remove the completion phase of SIFT, the rule still satisfies JR, consistency,
and polynomial-time computability. This version
may return fewer than~$k$ candidates and hence is not a standard
ABC rule.

The chosen reverse-order completion preserves
consistency, while completing with the first unelected candidates need not.
For example, let~$a\ord b\ord c$ and
$k=2$. The profiles consisting of~$\{a\}$ and of
$\{a,b\},\{c\},\{b,c\}$, respectively, both return~$\{a,b\}$
with first-unelected completion, whereas their union returns~$\{a,c\}$.
The cost of reverse-order completion is that SIFT may elect a candidate approved by nobody, as we show in \Cref{sec:axioms}.

Just as HAVOC fails JR, SIFT fails to extend D'Hondt, as the following result shows. Moreover, it fails PJR, and hence every stronger notion. PJR requires that every group of at least~$\ell\cdot\nicefrac{n}{k}$ voters who commonly approve at least~$\ell$ candidates, called \emph{$\ell$-cohesive}, has at least~$\ell$ committee members in the union of its approval sets. This leaves open the question of whether a polynomial-time computable, consistent rule can satisfy both axioms, or even stronger proportionality guarantees, or whether a corresponding impossibility result can be established.

\begin{theorem}
    \label{thm:sift:violates-pjr-and-dhondt}
    SIFT fails PJR and D'Hondt extension. 
\end{theorem}
\begin{proof}
    Consider six voters, four approving~$\{a,b,c\}$ and two
    approving~$\{d,e,f\}$, with committee size~$k=3$ and
    candidate order~$a\ord b\ord c\ord d\ord e\ord f$.
    The quota is~$\nicefrac{n}{k} = 2$. 
    
    The rule first elects~$a$,
    representing the first four voters, and then~$d$,
    representing the remaining two. No other candidate
    is selected during the greedy phase, and completion
    elects~$f$. Thus, the winning committee is
    $W=\{a,d,f\}$.
    The first four voters form a~$2$-cohesive group,
    as they constitute~$4=2\cdot\nicefrac{n}{k}$ voters and commonly
    approve three candidates. However, only one
    candidate from their approval union, namely~$a$,
    belongs to~$W$. Hence, PJR is violated.
    
    Moreover, this is a party-list profile with parties
    supported by four and two voters, respectively.
    D'Hondt assigns two seats to the first party and
    one to the second, whereas~$W$ assigns them one
    and two seats, respectively. Thus, the rule also
    fails the D'Hondt extension.
\end{proof}

\section{Limits of Proportionality under Consistency}
\label{sec:pr-lp}

HAVOC and SIFT show that, once neutrality is dropped, consistency and polynomial-time computability are compatible with proportionality, in particular with D'Hondt extension and JR. These guarantees are modest, and \Cref{thm:havoc:violatesJR,thm:sift:violates-pjr-and-dhondt} show that neither rule offers more. We now show that for two further standard axioms, perfect representation and laminar proportionality, consistency by itself is the obstacle: no consistent rule satisfies either of them, with or without neutrality and irrespective of computational considerations.

\begin{theorem}\label{thm:pr-lp-impossible}
    No consistent ABC rule satisfies perfect representation or laminar proportionality.
\end{theorem}
\begin{proof}
Suppose that $\R$ satisfies consistency and perfect representation.
Let $C=\{a,b,c,d\}$, let $k=3$, and consider the following profile
with twelve voters.

\begin{center}
\begin{tabular}{c|cccc}
 & $a$ & $b$ & $c$ & $d$\\
\hline
$v_1,v_2,v_3$ & $\checkmark$ & & &\\
$v_4,v_5,v_6$ & & $\checkmark$ & &\\
$v_7$        & $\checkmark$ & & $\checkmark$ &\\
$v_8$        & & $\checkmark$ & & $\checkmark$\\
$v_9$        & & $\checkmark$ & $\checkmark$ &\\
$v_{10}$     & $\checkmark$ & & & $\checkmark$\\
$v_{11},v_{12}$ & & & $\checkmark$ & $\checkmark$
\end{tabular}
\end{center}

We partition this electorate in two ways. Let $A$ be the profile
restricted to voters $v_1,v_2,v_4,v_7,v_8,v_{11}$, and let $B$
contain the remaining voters. Similarly, let $A'$ be the profile
restricted to voters $v_1,v_2,v_4,v_9,v_{10},v_{11}$, and let $B'$
contain the remaining voters. Thus, $A+B=A'+B'$, and each component
profile contains six voters.

We show that $W=\{a,b,c\}$ is the unique perfectly representing
committee for both $A$ and $B$. Each elected candidate must be
assigned exactly $6/3=2$ voters. For $A$, a perfect assignment is
obtained by assigning $v_1,v_2$ to $a$, $v_4,v_8$ to $b$, and
$v_7,v_{11}$ to $c$. For $B$, assign $v_3,v_{10}$ to $a$,
$v_5,v_6$ to $b$, and $v_9,v_{12}$ to $c$.

In both profiles, every perfectly representing committee must
contain $a$ and $b$, because there are voters approving only $a$
and only $b$. The only alternative to $W$ is therefore
$\{a,b,d\}$. In $A$, this would force $v_1,v_2,v_7$ to be
assigned to $a$; in $B$, it would force $v_5,v_6,v_9$ to be
assigned to $b$. Both exceed the capacity of two voters.
Hence, $\R(A,3)=\R(B,3)=\{W\}$.

For the second partition, $W'=\{a,b,d\}$ provides perfect
representation for both profiles. In $A'$, assign $v_1,v_2$
to $a$, $v_4,v_9$ to $b$, and $v_{10},v_{11}$ to $d$.
In $B'$, assign $v_3,v_7$ to $a$, $v_5,v_6$ to $b$, and
$v_8,v_{12}$ to $d$.

Again, $a$ and $b$ are mandatory. The alternative $\{a,b,c\}$
would force $v_1,v_2,v_{10}$ to be assigned to $a$ in $A'$,
and $v_5,v_6,v_8$ to be assigned to $b$ in $B'$.
Thus, $\R(A',3)=\R(B',3)=\{W'\}$.

Consistency now gives $\R(A+B,3)=\{W\}$ and
$\R(A'+B',3)=\{W'\}$. Since $A+B=A'+B'$ and $W\ne W'$,
this is a contradiction.

We now move to laminar proportionality.
Suppose that $\R$ satisfies consistency and laminar proportionality.
Let $C=\{a,b,c,d,e,f,g,h\}$, let $k=7$, and consider the following
profile with 42 voters.

\begin{center}
\renewcommand{\arraystretch}{1.2}
\begin{tabular}{c|cccccccc}
 & $a$ & $b$ & $c$ & $d$ & $e$ & $f$ & $g$ & $h$\\
\hline
$v_1$
 & $\checkmark$ & $\checkmark$ & & & & & &\\
$v_2$
 & & & & & & $\checkmark$ & $\checkmark$ &\\
$v_3,\ldots,v_7$
 & $\checkmark$ & $\checkmark$ & $\checkmark$ & & & & &\\
$v_8,\ldots,v_{12}$
 & $\checkmark$ & $\checkmark$ & & $\checkmark$ & & & &\\
$v_{13},\ldots,v_{17}$
 & $\checkmark$ & $\checkmark$ & & & $\checkmark$ & & &\\
$v_{18},\ldots,v_{22}$
 & $\checkmark$ & $\checkmark$ & & & & & & $\checkmark$\\
$v_{23},\ldots,v_{27}$
 & & & $\checkmark$ & & & $\checkmark$ & $\checkmark$ &\\
$v_{28},\ldots,v_{32}$
 & & & & $\checkmark$ & & $\checkmark$ & $\checkmark$ &\\
$v_{33},\ldots,v_{37}$
 & & & & & $\checkmark$ & $\checkmark$ & $\checkmark$ &\\
$v_{38},\ldots,v_{42}$
 & & & & & & $\checkmark$ & $\checkmark$ & $\checkmark$
\end{tabular}
\end{center}

For the first partition, let $A$ contain voters
$v_2,\ldots,v_{17}$ and $v_{38},\ldots,v_{42}$, and let $B$
contain the remaining voters. For the second, let $A'$ contain
$v_2$ and $v_8,\ldots,v_{27}$, and let $B'$ contain the remaining
voters. Each component profile contains 21 voters, and
$A+B=A'+B'$.
We first show that $A$ has the unique laminar proportional
committee $W=\{a,b,c,d,e,f,g\}$.
No candidate is universally approved in $A$. Its only split
into nonempty groups with disjoint approval unions separates
$v_3,\ldots,v_{17}$ from $v_2,v_{38},\ldots,v_{42}$:
all voters in the first group approve $a,b$, all voters in the
second approve $f,g$, and the two approval unions are disjoint.
The groups receive $7\cdot15/21=5$ and $7\cdot6/21=2$ seats,
respectively.
In the five-seat component, the profile is non-unanimous and
cannot be split into groups with disjoint approval unions.
Its universally approved candidates are exactly $a,b$.
After either is selected and removed, the other remains universal
in a non-unanimous profile and must also be selected.
Removing both leaves three equal groups of five voters approving
only $c$, only $d$, and only $e$. Each receives one of the
three remaining seats. This component therefore uniquely elects
$\{a,b,c,d,e\}$.
In the two-seat component, the same recursive argument requires
selecting $f,g$. Removing them leaves the empty ballot of $v_2$
and five ballots approving only $h$, with zero seats remaining.
These form two unanimous zero-seat subinstances satisfying the
balance condition $1\cdot0=5\cdot0$. Both select the empty
committee. Thus, this component uniquely elects $\{f,g\}$,
and $W$ is the unique laminar proportional committee for $A$.
The remaining profiles have the same two component structures,
with different candidate names. In $B$, the 15 voters
$v_{23},\ldots,v_{37}$ approve $\{c,f,g\}$, $\{d,f,g\}$,
or $\{e,f,g\}$ and uniquely elect $\{c,d,e,f,g\}$.
The other six voters, $v_1,v_{18},\ldots,v_{22}$, approve
$\{a,b\}$ or $\{a,b,h\}$ and uniquely elect $\{a,b\}$.
Hence, $W$ is also the unique laminar proportional committee
for $B$.

In $A'$, the 15 voters $v_8,\ldots,v_{22}$ approve
$\{a,b,d\}$, $\{a,b,e\}$, or $\{a,b,h\}$ and uniquely elect
$\{a,b,d,e,h\}$. The other six voters,
$v_2,v_{23},\ldots,v_{27}$, approve $\{f,g\}$ or $\{c,f,g\}$
and uniquely elect $\{f,g\}$. Consequently, the unique laminar proportional committee
for $A'$ is $W'=\{a,b,d,e,f,g,h\}$.

Finally, in $B'$, the 15 voters $v_{28},\ldots,v_{42}$ approve
$\{d,f,g\}$, $\{e,f,g\}$, or $\{f,g,h\}$ and uniquely elect
$\{d,e,f,g,h\}$. The other six voters, $v_1,v_3,\ldots,v_7$,
approve $\{a,b\}$ or $\{a,b,c\}$ and uniquely elect $\{a,b\}$.
Thus, $W'$ is also the unique laminar proportional committee for $B'$.

Laminar proportionality forces $\R(A,7)=\R(B,7)=\{W\}$ and
$\R(A',7)=\R(B',7)=\{W'\}$. By consistency,
$\R(A+B,7)=\{W\}$ and $\R(A'+B',7)=\{W'\}$.
This contradicts $A+B=A'+B'$, since $W\ne W'$.
\end{proof}

For perfect representation, \Cref{thm:pr-lp-impossible} complements a known computational barrier. Deciding whether a committee providing perfect representation exists is \NPc~\citep{san-elk-lac-fer-fis-bas-sko:j:proportional-justified-representation}, so no polynomial-time rule satisfies the axiom unless~$\poly=\NP$, consistent or not. Our result shows that consistency
rules out perfect representation altogether, even without
requiring efficient computation.\looseness-1

For laminar proportionality, the situation is reversed. In its weaker formulation, the axiom is satisfied by neutral polynomial-time rules such as MES~\citep{pet-sko:c:proportionality-and-the-limits-of-welfarism}, so neither neutrality nor tractability is the bottleneck. \citet{pet-sko:c:proportionality-and-the-limits-of-welfarism} show that no welfarist rule, and hence no Thiele rule, satisfies laminar proportionality; \Cref{thm:pr-lp-impossible} complements this by focusing on consistent rules, welfarist or not. Our proof relies on instances that are laminar only in the stronger formulation of \citet{los-chr-gro:c:proportional-budget-allocations}, so whether the impossibility also holds for the weaker one of \citet{pet-sko:c:proportionality-and-the-limits-of-welfarism} remains open.

\section{Further Properties of HAVOC and SIFT}
\label{sec:axioms}

In this section, we consider additional standard axiomatic properties and evaluate the two proposed rules from \Cref{sec:d'h,sec:JR} with respect to them. We show that HAVOC satisfies all of them, so abandoning neutrality does not necessarily come at the expense of other guarantees, whereas SIFT satisfies only some. The axioms we examine cover a broad range of aspects of how voting rules behave.

\begin{definition}
An ABC rule~$\R$ satisfies:
\begin{enumerate}[topsep=0pt,noitemsep,label=(\roman*)]
\item \emph{committee monotonicity} if, for every~$A$ and
$k<m$, each~$W\in\R(A,k)$ is
contained in some~$W'\in\R(A,k+1)$, and each such~$W'$
contains some~$W\in\R(A,k)$;
\item \emph{candidate monotonicity} if, whenever~$c$ belongs to some
winning committee and a voter adds~$c$ to their ballot,~$c$ still belongs
to some winning committee;
\item \emph{weak efficiency} if no winning committee contains a candidate
approved by nobody while excluding a candidate approved by somebody;
\item \emph{homogeneity} if
$\R(tA,k)=\R(A,k)$ for every integer~$t\geq1$, where~$tA$ consists of~$t$
disjoint copies of~$A$;
\item \emph{anonymity} if for profiles $A$ and $A'$ over
the same candidates and a bijection $\rho:V\to V'$
with $A'_{\rho(v)}=A_v$ for every $v\in V$, we have
$\R(A',k)=\R(A,k)$;
\item \emph{continuity} if, for every two profiles
$A,B$ over the same candidate set and every committee size $k$,
there exists a positive integer $t$ such that
$\R(tA+B,k)\subseteq \R(A,k)$.
\end{enumerate}
\end{definition}

We begin with HAVOC, which satisfies all of the considered axioms.

\begin{theorem}\label{lem:havoc-more-axioms}
    HAVOC satisfies committee monotonicity, candidate monotonicity, weak efficiency, homogeneity, anonymity, and continuity.
\end{theorem}
\begin{proof}
    We write~$s(c)$ for the HAVOC score of~${c\in\C}$.

    \proofsubparagraph{Committee monotonicity.} Every winning committee consists of~$k$ candidates
    with the largest scores. Adding an unselected candidate of maximum score
    produces a winning committee of size~$k+1$; conversely, removing
    one of minimum score preserves winning status at size~$k$.
    
    \proofsubparagraph{Candidate monotonicity.} Adding~$c$ to a voter's ballot increases~$s(c)$ and can only
    decrease the scores of other candidates, since those ranked after~$c$ in
    that ballot move one position down. Hence~$c$ cannot cease to belong to
    some highest-scoring size-$k$ committee.
    
    \proofsubparagraph{Weak efficiency.} Every approved candidate has a positive score; every unapproved candidate has score zero.\looseness-1
 
    \proofsubparagraph{Homogeneity.} Replicating voters multiplies all scores by the same factor.

    \proofsubparagraph{Anonymity.}
    Relabelling voters leaves every ballot's contribution
to each candidate unchanged and merely reorders the summands.
Hence, all candidate scores and winning committees remain unchanged.

\proofsubparagraph{Continuity.} Fix profiles $A,B$ and a committee size $k$. Write $S_P(W)$
for the HAVOC score of committee $W$ on profile $P$, and
choose $W^*\in \R_{\mathrm{HAVOC}}(A,k)$.
For every size-$k$ committee $U\notin \R_{\mathrm{HAVOC}}(A,k)$,
we have $S_A(W^*)-S_A(U)>0$. By additivity, the score difference
between $W^*$ and $U$ on $tA+B$ is
$t(S_A(W^*)-S_A(U))+S_B(W^*)-S_B(U)$.
This is positive for all sufficiently large~$t$.
There are finitely many committees, so one can choose a common
$t$ for which every committee losing on $A$ also loses on
$tA+B$. Thus,
$\R_{\mathrm{HAVOC}}(tA+B,k)\subseteq \R_{\mathrm{HAVOC}}(A,k)$.
If every size-$k$ committee wins on $A$, the inclusion holds
immediately.
\end{proof}

Now, we establish the relevant axiomatic guarantees of SIFT.

\begin{theorem}\label{lem:sift-more-axioms}
    SIFT satisfies candidate monotonicity, homogeneity, and anonymity but fails committee monotonicity, weak efficiency, and continuity.
\end{theorem}
\begin{proof}
    \proofsubparagraph{Candidate monotonicity.}
    If a voter adds an approval for candidate~$c$, every greedy decision
    preceding~$c$ remains unchanged. If~$c$ was selected greedily, its
    unrepresented support cannot decrease, and it remains selected. If~$c$
    was originally elected through completion, it either becomes selected
    in the greedy phase or, if it is still skipped, the entire greedy
    selection and completion remain unchanged. Hence~$c$ remains elected.
    
    \proofsubparagraph{Homogeneity.} Replicating all voters multiplies both the
    unrepresented support of every candidate and the quota by the same factor,
    so all greedy decisions and completion are unchanged.

   \proofsubparagraph{Anonymity.} Inductively, the unrepresented voters at
each step are exactly the relabeled copies of those in the
original execution. Every candidate therefore has the same
number of unrepresented supporters and faces the same threshold.
The greedy selections coincide, and reverse-order completion
also gives the same committee.\looseness-1

    \proofsubparagraph{Committee monotonicity.} Let
    $a\ord b\ord c$ and take two voters approving
    $\{a,c\}$ and~$\{b,c\}$, respectively. For~$k=1$ only~$c$
    reaches quota~$2$, so the winner is~$\{c\}$. For~$k=2$,
    $a$ and~$b$ both reach quota~$1$ in turn, so the winner is~$\{a,b\}$.
    The committees are not nested.
    
    \proofsubparagraph{Weak efficiency.} With the same order, take two voters
    approving~$\{a\}$ and~$\{b\}$ and~$k=1$. No candidate reaches
    quota~$2$, so reverse-order completion elects the unsupported candidate
    $c$, while supported candidates remain unelected.

\proofsubparagraph{Continuity.}
Let $C=\{a,b\}$, let $k=1$, and fix the order $a\succ b$.
Let $A$ consist of one voter approving $\{a\}$, and let $B$
consist of one voter approving $\{b\}$.
On $A$, SIFT selects $a$, so
$\R_{\mathrm{SIFT}}(A,1)=\{\{a\}\}$.
For every positive integer $t$, the profile $tA+B$ has
$t+1$ voters and threshold $(t+1)/1=t+1$.
Candidate $a$ has $t$ supporters and candidate $b$ has one,
so neither reaches the threshold. The greedy phase selects
nothing, and reverse-order completion selects $b$.
Consequently,
$\R_{\mathrm{SIFT}}(tA+B,1)=\{\{b\}\}$
for every $t\ge1$, violating continuity.
\end{proof}

\section{Conclusions}
We establish computational barriers to finding and verifying
winning committees under consistency and (weak forms of)
proportionality and neutrality.
By relaxing neutrality, we obtain two polynomial-time computable, consistent
rules satisfying D'Hondt extension and JR, respectively.
We also present impossibility results for perfect representation and laminar
proportionality, showing that some forms of proportionality remain
incompatible with consistency, regardless of neutrality or
computational assumptions.

The results of our paper leave a gap between the proportionality guarantees that consistent rules can and cannot achieve in polynomial time. It remains open whether there exists a non-neutral, polynomial-time computable, consistent rule that satisfies PJR, EJR, or both JR and D'Hondt extension.

\vspace{0.7cm}
{\small{\paragraph{Acknowledgements.} 
G. Papasotiropoulos was supported by the European Union (ERC, PRO-DEMOCRATIC, 101076570). Š. Schierreich was partially supported by the National Science Centre, Poland, UMO-2025/58/A/ST6/00371 and the European Union under the project Robotics and advanced industrial production (reg.~no.~CZ.02.01.01/00/22\_008/0004590). Views and opinions expressed are, however, those of the authors only and do not necessarily reflect those of the European Union or the European Research Council. Neither the European Union nor the granting authority can be held responsible for them. 
G. Papasotiropoulos thanks OpenAI for providing access to ChatGPT through the ChatGPT for Academic Researchers program.
During the preparation of this manuscript, the authors used LLMs to assist with exploring research ideas, developing and checking mathematical arguments and examples, and editing the manuscript. The authors take full responsibility for the results and the final text.}}

\begin{center}
\includegraphics[width=0.4\linewidth]{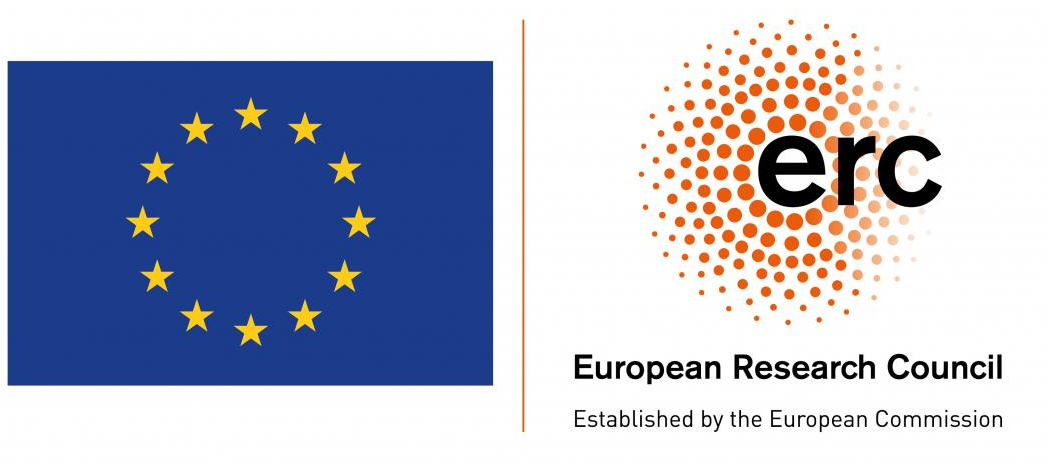}
\end{center}
\def\@mincrossrefs{99}
\bibliographystyle{plainnat}
{\small{
\bibliography{references}

\begin{thebibliography}{45}
\providecommand{\natexlab}[1]{#1}
\providecommand{\url}[1]{\texttt{#1}}
\expandafter\ifx\csname urlstyle\endcsname\relax
  \providecommand{\doi}[1]{doi: #1}\else
  \providecommand{\doi}{doi: \begingroup \urlstyle{rm}\Url}\fi

\bibitem[Aziz et~al.(2015)Aziz, Gaspers, Gudmundsson, Mackenzie, Mattei, and
  Walsh]{azi-gas-gud-mac-mat-wal:c:computational-aspects-of-multi-winner-approval-voting}
Haris Aziz, Serge Gaspers, Joachim Gudmundsson, Simon Mackenzie, Nicholas
  Mattei, and Toby Walsh.
\newblock Computational aspects of multi-winner approval voting.
\newblock In \emph{Proceedings of the 14th International Conference on
  Autonomous Agents and Multiagent Systems, {AAMAS}~'15}, pages 107--115,
  Richland, {SC}, {USA}, 2015. IFAAMAS.
\newblock URL \url{https://dl.acm.org/doi/10.5555/2772879.2772896}.

\bibitem[Aziz et~al.(2017)Aziz, Brill, Conitzer, Elkind, Freeman, and
  Walsh]{azi-bri-con-elk-fre-wal:j:justified-representation-in-approval-based-committee-voting}
Haris Aziz, Markus Brill, Vincent Conitzer, Edith Elkind, Rupert Freeman, and
  Toby Walsh.
\newblock Justified representation in approval-based committee voting.
\newblock \emph{Social Choice and Welfare}, 48\penalty0 (2):\penalty0 461--485,
  2017.
\newblock \doi{10.1007/s00355-016-1019-3}.

\bibitem[Blum et~al.(1973)Blum, Floyd, Pratt, Rivest, and
  Tarjan]{blu-flo-pra-riv-tar:j:time-bounds-for-selection}
Manuel Blum, Robert~W. Floyd, Vaughan Pratt, Ronald~L. Rivest, and Robert~E.
  Tarjan.
\newblock Time bounds for selection.
\newblock \emph{Journal of Computer and System Sciences}, 7\penalty0
  (4):\penalty0 448--461, 1973.
\newblock \doi{10.1016/s0022-0000(73)80033-9}.

\bibitem[Boehmer et~al.(2026)Boehmer, Dong, Kreisel, and
  Utke]{boe-don-kre-utk:t:approval-based-multiwinner-voting-with-candidate-qualities}
Niclas Boehmer, Chris Dong, Luca Kreisel, and Markus Utke.
\newblock Approval-based multiwinner voting with candidate qualities.
\newblock arXiv:2609.08830 [cs.GT], 2026.

\bibitem[B{\"{o}}hm et~al.(2026)B{\"{o}}hm, Bredereck, and
  Fluschnik]{boh-bre-flu:c:maximizing-index-diversity-in-committee-elections}
Paula B{\"{o}}hm, Robert Bredereck, and Till Fluschnik.
\newblock Maximizing index diversity in committee elections.
\newblock In \emph{Proceedings of the 25th International Conference on
  Autonomous Agents and Multiagent Systems, {AAMAS}~'26}, pages 1995--2003,
  Richland, {SC}, {USA}, 2026. {IFAAMAS}.
\newblock \doi{10.65109/LLTB9191}.

\bibitem[Brams(1990)]{bra:j:constrained-approval-voting}
Steven~J. Brams.
\newblock Constrained approval voting: {A} voting system to elect a governing
  board.
\newblock \emph{Interfaces}, 20\penalty0 (5):\penalty0 67--80, 1990.
\newblock \doi{10.1287/inte.20.5.67}.

\bibitem[Brams and Fishburn(2007)]{bra-fis:b:approval-voting}
Steven~J. Brams and Peter~C. Fishburn.
\newblock \emph{Approval Voting}.
\newblock Springer, New York, NY, USA, 2nd edition, 2007.
\newblock ISBN 978-0-387-49895-9.
\newblock \doi{10.1007/978-0-387-49896-6}.

\bibitem[Bredereck et~al.(2018)Bredereck, Faliszewski, Igarashi, Lackner, and
  Skowron]{bre-fal-iga-lac-sko:c:multiwinner-elections-with-diversity-constraints}
Robert Bredereck, Piotr Faliszewski, Ayumi Igarashi, Martin Lackner, and Piotr
  Skowron.
\newblock Multiwinner elections with diversity constraints.
\newblock In \emph{Proceedings of the 32nd {AAAI} Conference on Artificial
  Intelligence, {AAAI}~'18}, pages 933--940, Palo Alto, {CA}, {USA}, 2018. AAAI
  Press.
\newblock \doi{10.1609/aaai.v32i1.11457}.

\bibitem[Brill and
  Peters(2023)]{bri-pet:c:robust-and-verifiable-proportionality-axioms}
Markus Brill and Jannik Peters.
\newblock Robust and verifiable proportionality axioms for multiwinner voting.
\newblock In \emph{Proceedings of the 24th {ACM} Conference on Economics and
  Computation, {EC}~'23}, page 301, New York, {NY}, {USA}, 2023. {ACM}.
\newblock \doi{10.1145/3580507.3597785}.

\bibitem[Brill et~al.(2018)Brill, Laslier, and
  Skowron]{bri-las-sko:j:multiwinner-approval-rules-as-apportionment-methods}
Markus Brill, Jean{-}Fran{\c{c}}ois Laslier, and Piotr Skowron.
\newblock Multiwinner approval rules as apportionment methods.
\newblock \emph{Journal of Theoretical Politics}, 30\penalty0 (3):\penalty0
  358--382, 2018.
\newblock \doi{10.1177/0951629818775518}.

\bibitem[Celis et~al.(2018)Celis, Huang, and
  Vishnoi]{cel-hua-vis:c:multiwinner-voting-with-fairness-constraints}
L.~Elisa Celis, Lingxiao Huang, and Nisheeth~K. Vishnoi.
\newblock Multiwinner voting with fairness constraints.
\newblock In \emph{Proceedings of the 27th International Joint Conference on
  Artificial Intelligence, {IJCAI}~'18}, pages 144--151. ijcai.org, 2018.
\newblock \doi{10.24963/ijcai.2018/20}.

\bibitem[Chamberlin and
  Courant(1983)]{cha-cou:j:representative-deliberations-and-representative-decisions}
John~R. Chamberlin and Paul~N. Courant.
\newblock Representative deliberations and representative decisions:
  Proportional representation and the {B}orda rule.
\newblock \emph{American Political Science Review}, 77\penalty0 (3):\penalty0
  718--733, 1983.
\newblock \doi{10.2307/1957270}.

\bibitem[Delemazure et~al.(2023)Delemazure, Demeulemeester, Eberl, Israel, and
  Lederer]{del-dem-ebe-isr-led:c:strategyproofness-and-proportionality-in-party-approval-multiwinner-elections}
Th{\'{e}}o Delemazure, Tom Demeulemeester, Manuel Eberl, Jonas Israel, and
  Patrick Lederer.
\newblock Strategyproofness and proportionality in party-approval multiwinner
  elections.
\newblock In \emph{Proceedings of the 37th {AAAI} Conference on Artificial
  Intelligence, {AAAI}~'23}, pages 5591--5599, Washington, {DC}, {USA}, 2023.
  AAAI Press.
\newblock \doi{10.1609/aaai.v37i5.25694}.

\bibitem[D'Hondt(1882)]{dho:b:dhondt-method}
Victor D'Hondt.
\newblock \emph{Syst{\`e}me pratique et raisonn{\'e} de repr{\'e}sentation
  proportionnelle}.
\newblock Librairie C. Muquardt, Brussels, 1882.

\bibitem[Do et~al.(2022)Do, Hervouin, Lang, and
  Skowron]{do-her-lan-sko:c:online-approval-committee-elections}
Virginie Do, Matthieu Hervouin, J{\'{e}}r{\^{o}}me Lang, and Piotr Skowron.
\newblock Online approval committee elections.
\newblock In \emph{Proceedings of the 31st International Joint Conference on
  Artificial Intelligence, {IJCAI}~'22}, pages 251--257. ijcai.org, 2022.
\newblock \doi{10.24963/ijcai.2022/36}.

\bibitem[Dong(2026)]{don:t:jointly-satisfying-pareto-optimality-and-justified-representation-is-np-hard}
Chris Dong.
\newblock Jointly satisfying {P}areto optimality and justified representation
  is {NP}-hard in approval-based multiwinner voting.
\newblock arXiv:2609.08357 [cs.GT], 2026.

\bibitem[Dong and
  Lederer(2024)]{don-led:c:refined-characterizations-of-approval-based-committee-scoring-rules}
Chris Dong and Patrick Lederer.
\newblock Refined characterizations of approval-based committee scoring rules.
\newblock In \emph{Proceedings of the 38th {AAAI} Conference on Artificial
  Intelligence, {AAAI}~'24}, pages 9670--9678, Washington, {DC}, {USA}, 2024.
  AAAI Press.
\newblock \doi{10.1609/aaai.v38i9.28824}.

\bibitem[Elkind et~al.(2017)Elkind, Faliszewski, Skowron, and
  Slinko]{elk-fal-sko-sli:j:properties-of-multiwinner-voting-rules}
Edith Elkind, Piotr Faliszewski, Piotr Skowron, and Arkadii Slinko.
\newblock Properties of multiwinner voting rules.
\newblock \emph{Social Choice and Welfare}, 48\penalty0 (3):\penalty0 599--632,
  2017.
\newblock \doi{10.1007/s00355-017-1026-z}.

\bibitem[Faliszewski et~al.(2017)Faliszewski, Skowron, Slinko, and
  Talmon]{fal-sko-sli-tal:ch:multiwinner-voting}
Piotr Faliszewski, Piotr Skowron, Arkadii Slinko, and Nimrod Talmon.
\newblock Multiwinner voting: {A} new challenge for social choice theory.
\newblock In Ulle Endriss, editor, \emph{Trends in Computational Social
  Choice}, chapter~2, pages 27--47. AI Access, 2017.
\newblock ISBN 978-1-326-91209-3.

\bibitem[Garey and Johnson(1979)]{gar-joh:b:computers-and-intractability}
Michael~R. Garey and David~S. Johnson.
\newblock \emph{Computers and Intractability: {A} Guide to the Theory of
  {NP}-Completeness}.
\newblock W. H. Freeman \& Co., San Francisco, CA, USA, 1979.
\newblock ISBN 978-0-7167-1045-5.

\bibitem[Lackner and
  Skowron(2018)]{lac-sko:c:approval-based-multi-winner-rules-and-strategic-voting}
Martin Lackner and Piotr Skowron.
\newblock Approval-based multi-winner rules and strategic voting.
\newblock In \emph{Proceedings of the 27th International Joint Conference on
  Artificial Intelligence, {IJCAI}~'18}, pages 340--346. ijcai.org, 2018.
\newblock \doi{10.24963/ijcai.2018/47}.

\bibitem[Lackner and
  Skowron(2021)]{lac-sko:j:consistent-approval-based-multi-winner-rules}
Martin Lackner and Piotr Skowron.
\newblock Consistent approval-based multi-winner rules.
\newblock \emph{Journal of Economic Theory}, 192:\penalty0 105173, 2021.
\newblock \doi{10.1016/j.jet.2020.105173}.

\bibitem[Lackner and
  Skowron(2023)]{lac-sko:b:multiwinner-voting-with-approval-preferences}
Martin Lackner and Piotr Skowron.
\newblock \emph{Multi-Winner Voting with Approval Preferences}.
\newblock Springer Briefs in Intelligent Systems. Springer, Cham, 2023.
\newblock ISBN 978-3-031-09015-8.
\newblock \doi{10.1007/978-3-031-09016-5}.

\bibitem[Lang and
  Skowron(2018)]{lan-sko:j:multi-attribute-proportional-representation}
J{\'{e}}r{\^{o}}me Lang and Piotr Skowron.
\newblock Multi-attribute proportional representation.
\newblock \emph{Artificial Intelligence}, 263:\penalty0 74--106, 2018.
\newblock \doi{10.1016/j.artint.2018.07.005}.

\bibitem[Lassota and
  Sornat(2026)]{las-sor:c:algorithms-for-structured-elections-under-thiele-voting-rules}
Alexandra Lassota and Krzysztof Sornat.
\newblock Algorithms for structured elections under {Thiele} voting rules.
\newblock In \emph{Proceedings of the 40th {AAAI} Conference on Artificial
  Intelligence, {AAAI}~'26}, pages 17084--17092, Washington, {DC}, {USA}, 2026.
  {AAAI} Press.
\newblock \doi{10.1609/aaai.v40i20.38757}.

\bibitem[Los et~al.(2022)Los, Christoff, and
  Grossi]{los-chr-gro:c:proportional-budget-allocations}
Maaike Los, Zo{\'{e}} Christoff, and Davide Grossi.
\newblock Proportional budget allocations: Towards a systematization.
\newblock In \emph{Proceedings of the 31st International Joint Conference on
  Artificial Intelligence, {IJCAI}~'22}, pages 398--404. ijcai.org, 2022.
\newblock \doi{10.24963/ijcai.2022/57}.

\bibitem[May(1952)]{may:j:a-set-of-independent-necessary-and-sufficient-conditions-for-simple-majority-decision}
Kenneth~O. May.
\newblock A set of independent necessary and sufficient conditions for simple
  majority decision.
\newblock \emph{Econometrica}, 20\penalty0 (4):\penalty0 680--684, 1952.
\newblock \doi{10.2307/1907651}.

\bibitem[Moulin(1988)]{mou:b:axioms-of-cooperative-decision-making}
Herv{\'{e}} Moulin.
\newblock \emph{Axioms of Cooperative Decision Making}, volume~15 of
  \emph{Econometric Society Monographs}.
\newblock Cambridge University Press, 1988.
\newblock \doi{10.1017/CCOL0521360552}.

\bibitem[Myerson(1995)]{mye:j:axiomatic-derivation-of-scoring-rules-without-the-ordering-assumption}
Roger~B. Myerson.
\newblock Axiomatic derivation of scoring rules without the ordering
  assumption.
\newblock \emph{Social Choice and Welfare}, 12\penalty0 (1):\penalty0 59--74,
  1995.
\newblock \doi{10.1007/BF00182193}.

\bibitem[Obraztsova et~al.(2011)Obraztsova, Elkind, and
  Hazon]{obr-elk-haz:c:ties-matter-complexity-of-voting-manipulation-revisited}
Svetlana Obraztsova, Edith Elkind, and Noam Hazon.
\newblock Ties matter: Complexity of voting manipulation revisited.
\newblock In \emph{Proceedings of the 10th International Conference on
  Autonomous Agents and Multiagent Systems, {AAMAS}~'11}, pages 71--78,
  Richland, {SC}, {USA}, 2011. IFAAMAS.
\newblock URL \url{https://dl.acm.org/doi/10.5555/2030470.2030481}.

\bibitem[Papadimitriou(1994)]{pap:b:computational-complexity}
Christos~H. Papadimitriou.
\newblock \emph{Computational Complexity}.
\newblock Addison-Wesley, Reading, MA, USA, 1994.
\newblock ISBN 0-201-53082-1.

\bibitem[Peters(2018)]{pet:c:proportionality-and-strategyproofness-in-multiwinner-elections}
Dominik Peters.
\newblock Proportionality and strategyproofness in multiwinner elections.
\newblock In \emph{Proceedings of the 17th International Conference on
  Autonomous Agents and MultiAgent Systems, {AAMAS}~'18}, pages 1549--1557,
  Richland, {SC}, {USA}, 2018. IFAAMAS.
\newblock URL \url{https://dl.acm.org/doi/10.5555/3237383.3237931}.

\bibitem[Peters and
  Skowron(2020)]{pet-sko:c:proportionality-and-the-limits-of-welfarism}
Dominik Peters and Piotr Skowron.
\newblock Proportionality and the limits of welfarism.
\newblock In \emph{Proceedings of the 21st {ACM} Conference on Economics and
  Computation, {EC}~'20}, pages 793--794, New York, {NY}, {USA}, 2020. {ACM}.
\newblock \doi{10.1145/3391403.3399465}.

\bibitem[Peters et~al.(2021)Peters, Pierczy{\'n}ski, and
  Skowron]{pet-pie-sko:c:proportional-participatory-budgeting-with-additive-utilities}
Dominik Peters, Grzegorz Pierczy{\'n}ski, and Piotr Skowron.
\newblock Proportional participatory budgeting with additive utilities.
\newblock In \emph{Proceedings of the 35th Conference on Neural Information
  Processing Systems, {NeurIPS}~'21}, pages 12726--12737, Red Hook, NY, USA,
  2021. Curran Associates, Inc.
\newblock URL
  \url{https://proceedings.neurips.cc/paper_files/paper/2021/file/69f8ea31de0c00502b2ae571fbab1f95-Paper.pdf}.

\bibitem[Procaccia et~al.(2008)Procaccia, Rosenschein, and
  Zohar]{pro-ros-zoh:j:on-the-complexity-of-achieving-proportional-representation}
Ariel~D. Procaccia, Jeffrey~S. Rosenschein, and Aviv Zohar.
\newblock On the complexity of achieving proportional representation.
\newblock \emph{Social Choice and Welfare}, 30\penalty0 (3):\penalty0 353--362,
  2008.
\newblock \doi{10.1007/S00355-007-0235-2}.

\bibitem[Sainte-Lagu{\"e}(1910)]{sai:j:sainte-lague-method}
Andr{\'e} Sainte-Lagu{\"e}.
\newblock La repr{\'e}sentation proportionnelle et la m{\'e}thode des moindres
  carr{\'e}s.
\newblock \emph{Annales scientifiques de l'{\'E}cole Normale Sup{\'e}rieure},
  27:\penalty0 529--542, 1910.

\bibitem[S{\'{a}}nchez{-}Fern{\'{a}}ndez and
  Fisteus(2019)]{san-fis:c:monotonicity-axioms-in-approval-based-multi-winner-voting-rules}
Luis S{\'{a}}nchez{-}Fern{\'{a}}ndez and Jes{\'{u}}s~A. Fisteus.
\newblock Monotonicity axioms in approval-based multi-winner voting rules.
\newblock In \emph{Proceedings of the 18th International Conference on
  Autonomous Agents and MultiAgent Systems, {AAMAS}~'19}, pages 485--493,
  Richland, {SC}, {USA}, 2019. IFAAMAS.
\newblock URL \url{https://dl.acm.org/doi/10.5555/3306127.3331731}.

\bibitem[S{\'{a}}nchez{-}Fern{\'{a}}ndez
  et~al.(2026)S{\'{a}}nchez{-}Fern{\'{a}}ndez, Elkind, Lackner, Garc{\'{\i}}a,
  Fisteus, Basanta{-}Val, and
  Skowron]{san-elk-lac-fer-fis-bas-sko:j:proportional-justified-representation}
Luis S{\'{a}}nchez{-}Fern{\'{a}}ndez, Edith Elkind, Martin Lackner,
  Norberto~Fern{\'{a}}ndez Garc{\'{\i}}a, Jes{\'{u}}s~A. Fisteus, Pablo
  Basanta{-}Val, and Piotr Skowron.
\newblock Proportional justified representation.
\newblock \emph{Artificial Intelligence}, 353:\penalty0 104503, 2026.
\newblock \doi{10.1016/j.artint.2026.104503}.

\bibitem[Skowron et~al.(2016)Skowron, Faliszewski, and
  Lang]{sko-fal-lan:j:finding-a-collective-set-of-items}
Piotr Skowron, Piotr Faliszewski, and J{\'{e}}r{\^{o}}me Lang.
\newblock Finding a collective set of items: From proportional
  multirepresentation to group recommendation.
\newblock \emph{Artificial Intelligence}, 241:\penalty0 191--216, 2016.
\newblock \doi{10.1016/j.artint.2016.09.003}.

\bibitem[Skowron et~al.(2019)Skowron, Faliszewski, and
  Slinko]{sko-fal-sli:j:axiomatic-characterization-of-committee-scoring-rules}
Piotr Skowron, Piotr Faliszewski, and Arkadii Slinko.
\newblock Axiomatic characterization of committee scoring rules.
\newblock \emph{Journal of Economic Theory}, 180:\penalty0 244--273, 2019.
\newblock \doi{10.1016/j.jet.2018.12.011}.

\bibitem[Smith(1973)]{smi:j:aggregation-of-preferences-with-variable-electorate}
John~H. Smith.
\newblock Aggregation of preferences with variable electorate.
\newblock \emph{Econometrica}, 41\penalty0 (6):\penalty0 1027--1041, 1973.
\newblock \doi{10.2307/1914033}.

\bibitem[S{\"{o}}nmez and
  Yenmez(2022)]{son-yen:j:affirmative-action-in-india-via-vertical-horizontal-and-overlapping-reservations}
Tayfun S{\"{o}}nmez and M.~Bumin Yenmez.
\newblock Affirmative action in {India} via vertical, horizontal, and
  overlapping reservations.
\newblock \emph{Econometrica}, 90\penalty0 (3):\penalty0 1143--1176, 2022.
\newblock \doi{10.3982/ECTA17788}.

\bibitem[Thiele(1895)]{thi:j:om-flerfoldsvalg}
Thorvald~N. Thiele.
\newblock Om flerfoldsvalg.
\newblock \emph{Oversigt over det Kongelige Danske Videnskabernes Selskabs
  Forhandlinger}, pages 415--441, 1895.

\bibitem[Young(1974)]{you:j:an-axiomatization-of-bordas-rule}
H.~Peyton Young.
\newblock An axiomatization of {Borda's} rule.
\newblock \emph{Journal of Economic Theory}, 9\penalty0 (1):\penalty0 43--52,
  1974.
\newblock \doi{10.1016/0022-0531(74)90073-8}.

\bibitem[Young(1975)]{you:j:social-choice-scoring-functions}
H.~Peyton Young.
\newblock Social choice scoring functions.
\newblock \emph{SIAM Journal on Applied Mathematics}, 28\penalty0 (4):\penalty0
  824--838, 1975.
\newblock \doi{10.1137/0128067}.

\end{thebibliography}
}}

\end{document}